\documentclass[notitlepage, 12pt]{amsart}
\usepackage{amsthm, amsmath, amsaddr, amssymb, graphicx, dsfont}
\usepackage[dvipsnames]{xcolor}

\usepackage{natbib}
\usepackage{kbordermatrix}
\usepackage{caption}
\usepackage{enumitem}\usepackage{mathtools}
\usepackage{upgreek}
\usepackage{adjustbox}
\usepackage{cancel}
\usepackage{authblk}
\usepackage{amssymb}
\usepackage{enumitem}
\usepackage{tikz}
\usetikzlibrary{calc,intersections,through,backgrounds}
\usepackage{pgfplots} 
\usepackage[capposition=bottom]{floatrow}
\usepackage{url}
\usepackage{geometry}
\usepackage[
    colorlinks=true,
    linkcolor=Blue,
    citecolor=Brown]{hyperref}

\usepackage{float}
\usepackage{tabularx}
\usepackage{array, makecell}
\usepackage{nicematrix}
\usepackage[normalem]{ulem}

\NewExpandableDocumentCommand\mcc{O{1}m}%
                                 {\multicolumn{#1}{c}{#2}}
\pgfplotsset{compat=1.18}

\newtheorem{lemma}{Lemma}
\newtheorem{proposition}{Proposition}
\newtheorem{corollary}{Corollary}

\begin{document}

\renewcommand*{\thefootnote}{\fnsymbol{footnote}}

\thispagestyle{empty}

\begin{center}
{\Large Diversity, Disagreement, and Information Aggregation}\footnote{Tilman B\"orgers thanks the Cowles Foundation at Yale University for its hospitality while he was working on this paper. DeepSeek was used for language polishing.}
\end{center}\vskip 1cm 

\begin{center}
by 
Xienan Cheng\footnote{Institute for Advanced Study, Wuhan University; Economics and Management School, Wuhan University. xienanc@umich.edu.}  \textcircled{r}
Tilman B\"orgers\footnote{Department of Economics, University of Michigan. tborgers@umich.edu.} 
\end{center}\vskip 1cm 


\begin{center}
\textbf{Abstract}
\end{center}

\begin{quote}
Two imperfectly informed experts are hired to advise a decision maker. The experts are assumed to report their private information truthfully.  In this paper we compare the informativeness of different joint (conditional on the true state) distributions of the experts' private signals, keeping the conditional marginal distribution of each expert's private signal given and fixed. Our comparisons use Blackwell's \citep{Blackwell1951} notion of informativeness. We interpret ``diversity'' as disagreement among experts about which state is more likely to be the true state. We find that more disagreement in one or both states may increase informativeness. Some forms of disagreement may thus be a manifestation of beneficial diversity.


\end{quote}

\newpage

\setcounter{page}{1}
\renewcommand*{\thefootnote}{\arabic{footnote}}
\setcounter{footnote}{0}

\section{Introduction}

Diversity of the membership of decision making committees is often viewed as desirable. There are many possible reasons for the desirability of diversity. In this paper we focus on one particular such reason: diversity may increase the value of committee members' shared information. To focus on this particular reason we consider a committee the members of which have no reason to strategically misrepresent their private information, and therefore report this information truthfully. The committee's information thus is the combination of all members' private information. If committee members' private information is perfectly correlated, then there is no disagreement among them, and the value of the committee's combined information is as if there were only a single committee member. This benchmark suggests that disagreement among experts may be a source of value. \medskip

To formalize this question we focus in this paper on the \emph{joint} distribution of committee members' private signals, conditional on the possible true states of the world, and we take as given and fixed the \emph{marginal} distribution of each member's private signals, conditional on the possible true states of the world. We consider a setting where multiple joint distributions are ex ante available and ask which one the decision-maker should prefer. For example, suppose the decision maker already consults one expert and must choose an additional expert from a set of candidates. All candidates have the same conditional marginal signal distribution, but their signals are correlated with the existing expert's signal in different ways. The decision maker would like to identify the candidate whose joint information with the existing expert is the most informative. We use Blackwell's \citep{Blackwell1951} order of experiments to compare different possible conditional joint distributions of the private signals. We interpret diversity as the disagreement among experts and ask which form, and how much, diversity is desirable in the sense of leading to Blackwell more informative joint signals.\medskip

For most of the paper, we assume that there are only two possible states of the world. Blackwell comparisons are known to be less complex when there are only two states of the world than when there are more than two states of the world \citep[see e.g.][]{Borgers2024}. We also focus for simplicity on the case that there are only two experts. Finally, in most parts of the paper, we assume that each expert's private signal has only two realizations. This framework facilitates the definition of ``agreement'' and ``disagreement'' among experts. By ``agreement'' we mean that each expert's signal realization, by itself, makes the same state appear more likely than it is under the prior. The opposite corresponds to the case of ``disagreement.''  It turns out that understanding the case of two realizations is a useful tool for analyzing the case of more than two realizations. We show how our findings for the two realization case can be used to derive related results about the more general case.\medskip

We begin by asking whether the Blackwell worst joint distribution minimizes the probability of disagreement. Posing the question in this way assumes, implicitly, that there is a unique Blackwell worst joint distribution, that is, a joint distribution that is Blackwell dominated by all other distributions. We prove that this is indeed the case. We then show that Blackwell worst joint distributions either minimize the probability of disagreement, or make disagreement incrementally uninformative.\medskip

We next focus on the case in which signals are conditionally independent. This is frequently assumed in the literature. We study the upper contour set of the conditionally independent distribution in the Blackwell order. One result is that conditionally independent signals are strictly Blackwell dominated by some other joint distribution that has a higher probability of disagreement in one or both states.\footnote{Getting an ``independent second opinion'' might not always be the best one can do.} Some of our results about this upper contour set apply also to joint distributions other than conditional independence. \medskip

Finally, we ask which joint signal distributions are not Blackwell dominated. We find that the set of Blackwell undominated joint distributions is a surprisingly small subset of the set of all joint distributions that are compatible with given marginals, but it may contain more than one element. Specifically, we show that Blackwell undominated joint distributions can be found by maximizing certain probabilities of disagreements among experts.\medskip

 We acknowledge that not all joint distributions may be feasible committee compositions. This is why our focus is not exclusively on Blackwell undominated joint distributions, but also on upper contour sets of given distributions. These sets  indicate how improvements can be achieved even if undominated joint distributions are not feasible.\medskip

We distinguish two channels through which disagreement can affect informativeness. Under the first, more disagreement in both states makes agreement realizations more informative. Under the second, more disagreement in one state and less in the other makes the state-dependent pattern of disagreement informative.\medskip

We present our model of diversity and disagreement in Section \ref{model}. In Section \ref{BlackwellWorst} we consider joint distributions of signals that are worst in the Blackwell order, asking whether these distributions also minimize the probability of disagreement. In Section \ref{BlackwellImprovements} we consider how a given joint distribution can be improved in the Blackwell order, giving particular attention to potential improvements of conditionally independent signals. In Section \ref{BlackwellUndominated} we consider joint distributions that are not Blackwell dominated by any other distributions. Section \ref{extensions} presents extensions to finite states and to binary states with finite signal realizations, and Section \ref{conclusion} concludes.\medskip

\textbf{Related Literature:} This paper is related to \cite{Ladha1992} who considers in a common interest setting the likelihood that non-strategic, honest majority voting will produce the correct choice from a set of two alternatives. Unlike traditional formalizations of Condorcet's Jury Theorem \cite{Ladha1992}  allows for voters' signals to be positively or negatively correlated, and he argues extensively for the real world plausibility of such correlation. He demonstrates how positive correlation among votes reduces the likelihood of the vote being correct. Majority voting is for a finite number of voters not necessarily the best way of pooling voters' information. By contrast, in this paper we assume that the pooled information is used optimally.\footnote{See, for example, \cite{Pivato2017} for a summary of subsequent literature on correlated information and democratic decision making.} \medskip

\cite{HongPage2025} pursue a related, but different approach to collective decision making by majority voting. They assume that individuals' voting strategies for a binary vote are exogenously given, and describe the likelihood of accurate decisions as a function of the average probability that individual votes are correct, and of a measure of diversity of individuals' votes, where diversity is interpreted as the likelihood of disagreements. Their results say that increased diversity may, but need not, imply increased accuracy.\footnote{Related work is \cite{HongPage2009}.}\medskip

Another applied context in which the issue of correlation among multiple signals has been raised is the principal-agent problem. This setting differs from ours because the unobserved true state of the world is endogenous - it is the agent's unobserved action. But \cite{RajanSarath1997} obtain results some of which, as they observe, carry over to the setting in which the state is exogenous. One can show that those results in \cite{RajanSarath1997}  that extend to the case of an exogenous state are implications of our more general Proposition \ref{MovingAway}.\medskip

\cite{ClemenWinkler1985} study a model in which state and signals are jointly normally distributed. They show for the case of positive correlation among signals that a smaller correlation makes signals  more beneficial. Their model, unlike ours, does not allow the conditional correlation of signals to depend on the true state, and they invoke an additional auxiliary assumption\footnote{Their inequality (13).} that rules out some effects that we study. They mention speculatively that in some contexts negatively correlated signals may be more valuable than independent signals.  This speculation  is related to our Proposition \ref{MovingAway}.\medskip

\cite{DiTillio2021} investigate a particular form of dependence among signals, namely that generated by selecting a few maximal signal realizations from a larger independent sample. In comparison to independent sampling, this selection creates not only dependence among signals, but it also modifies the marginal distributions of signals. \cite{DiTillio2021} construct a multi-dimensional extension of the \cite{Lehmann1988} order of experiments and show that sample selection may increase or reduce the Lehmann informativeness of experiments in comparison to independent sampling.\medskip

This paper is also related to \cite{BorgersEtAl2013} in which complementarity of signals is defined. One can interpret our paper as a study of ways in which the complementarity of two signals can be improved. By contrast, \cite{BorgersEtAl2013}  defines complementarity as a binary notion: signals are either complementary, or they are not.\medskip

Our paper is also related to \cite{DIL2023}. They consider a decision maker who has access to two signals and who knows the conditional marginal distributions of these signals, but does not know their joint distribution. Their decision maker uses a maxmin criterion to resolve this uncertainty, and therefore focuses on Blackwell worst distributions. In Section \ref{BlackwellWorst} below we also consider Blackwell worst joint distributions. While \cite{DIL2023} already show the existence of such distributions in the case of two states, we also prove their uniqueness and analyze some of their properties.\medskip

\cite{BrooksFrankelKamenica2024} characterize when one signal is preferred to another regardless of the decision problem and regardless of the joint distribution of these signals and other signals that might be available to the decision maker. They obtain a condition that is significantly more demanding than Blackwell dominance. Their objective is thus  to rank marginal distributions regardless of the joint distribution, whereas our paper compares  joint distributions for fixed marginal distributions.\vskip 1cm

\section{A Simple Model of Diversity and Disagreement}
\label{model}

We consider a decision maker who consults two experts, $i\in\{A,B\}$, to gather information about the state of the world. There are two possible states of the world: $\omega_g$ and $\omega_b$, where for concreteness we refer to $\omega_g$ as the ``good state'' and to $\omega_b$ as the ``bad state of the world.'' Both states have prior probability $1/2$. Each expert $i$ observes a signal $s^i$. Proposition \ref{decomposition} indicates that results for the case that the number of signal realizations is small can be used to derive results for the case of many signal realizations. Here, we assume that each signal $s^i$ has just  two possible realizations: $s^i_g$ and $s^i_b$. The probability of expert $A$'s signal realization being $s^A_g$ in state $\omega_g$ is $\alpha_g$, and the probability of expert $A$'s signal realization being $s^A_b$ in state $\omega_b$ is $\alpha_b$. The analogous probabilities for expert $B$ are denoted by $\beta_g$ and $\beta_b$. We assume that all these probabilities are strictly between 0 and 1. We also assume that both signals are not completely uninformative. It is then without loss of generality to assume that for each expert $i$ Bayesian updating after observing signal realization $s^i_g$ leads to an updated probability of state $\omega_g$ larger than $1/2$, and observing signal realization $s^i_b$ leads to an updated probability of state $\omega_b$ larger than $1/2$. This assumption holds if and only if:
\begin{equation}
\frac{\alpha_g}{1-\alpha_b}>1 \quad \mbox{ and } \quad \frac{\beta_g}{1-\beta_b}>1,
\label{PosteriorNormalization1}
\end{equation}
which can also be written as:
\begin{equation}
\alpha_g+\alpha_b>1 \quad \mbox{ and } \quad \beta_g+\beta_b>1.
\label{PosteriorNormalization2}
\end{equation}
 With this assumption we can refer to signal realization $s^i_g$ as ``good news,'' and to signal realization $s^i_b$ as ``bad news.''\medskip

We assume that each expert reports the realization of their signal truthfully to the decision maker. To be able to use Bayes' law to update her beliefs about the state after receiving both reports, the decision maker must know the joint distribution of the two signals conditional on each state. The conditional joint distributions that are compatible with the assumptions introduced so far are displayed in Table~\ref{joint1}. We say that the two experts disagree if one observes \(s_g\) and the other observes \(s_b\), and that they agree otherwise. We interpret diversity as the possibility of disagreement among experts.\medskip 
 
\begin{table}[h]
    \begin{center}
    \setcellgapes{3pt}
    \makegapedcells
\begin{tabular}{c | *{2}{>{$}w{c}{6em}<{$} |}}
\mcc{}  & \mcc{$s^B_g$}     & \mcc{$s^B_b$}     \\
    \cline{2-3}
$s^A_g$       & \alpha_g-d_g  & d_g \\
    \cline{2-3}
$s^A_b$       & (\beta_g-\alpha_g)+d_g   & (1-\beta_g)-d_g  \\
    \cline{2-3}
\mcc{}  & \mcc[2]{$\omega_g$}
\end{tabular}
    \hskip 15mm
\begin{tabular}{c | *{2}{>{$}w{c}{6em}<{$} |}}
\mcc{}  & \mcc{$s^B_g$}     & \mcc{$s^B_b$}     \\
    \cline{2-3}
$s^A_g$       & (1-\beta_b)-d_b & (\beta_b-\alpha_b)+d_b  \\
    \cline{2-3}
$s^A_b$       &  d_b   & \alpha_b-d_b   \\
    \cline{2-3}
\mcc{}  & \mcc[2]{$\omega_b$}
\end{tabular}
    \end{center}
\captionof{table}{A generic joint signal distribution.}
\label{joint1}
\end{table}

Table~\ref{joint1} shows a pair of conditional joint distributions with two parameters: $d_g$ and $d_b$. These two parameters are the probabilities of particular types of disagreements in states $\omega_g$ and  $\omega_b$.  The particular type of disagreement is the one that results if expert $A$ observes the ``correct'' signal realization (for example: $s^A_g$ if the state is good), and expert $B$ observes the ``incorrect'' signal realization. The probability of the reverse type of disagreement is equal to $d_g$ (resp. $d_b$) plus a constant that depends on the parameters of the marginal distributions. To ensure that all probabilities in Table~\ref{joint1} are non-negative, the two parameters have to satisfy: 
\begin{equation}
\begin{split}
  \max\{0, \alpha_g-\beta_g\} & \leq d_g \leq \min\{\alpha_g, 1-\beta_g\} , \text{ and} \\
  \max\{0, \alpha_b-\beta_b\} & \leq d_b \leq \min\{\alpha_b, 1-\beta_b\} \,.
\end{split}
\label{range}
\end{equation}
We denote the left hand side of the first inequality by $\underline d_g$, and the right hand side of the first inequality by $\bar d_g$. We denote the left hand side of the second inequality by $\underline d_b$, and the right hand side of the second inequality by $\bar d_b$. We say that a joint distribution minimizes (respectively, maximizes) the probability of disagreement if \(d_g=\underline{d}_g\) and \(d_b=\underline{d}_b\) (respectively, \(d_g=\bar{d}_g\) and \(d_b=\bar{d}_b\)). If the extremal value applies to only one state, we name that state explicitly.

\vskip 1cm 

\section{Minimizing the Probability of  Disagreement\\ and Minimizing Informativeness}
\label{BlackwellWorst}

When the marginal distributions are identical, perfect correlation yields the joint distribution that minimizes the benefit that the decision maker gets from observing both experts' reports, and it also minimizes the probability of disagreement. In this section we therefore ask whether the joint distribution that minimizes this benefit is generally the one that minimizes the probability of disagreement.\medskip

One might think that the joint distribution that minimizes the decision maker's benefit will depend on the decision problem she faces. However, this is not the case. There is a unique joint distribution that is strictly Blackwell dominated\footnote{By ``strictly Blackwell dominates'' we mean Blackwell dominance in only one direction.} by all other distributions. We call such a joint distribution ``Blackwell worst.''\footnote{\cite{DIL2023}, Lemma 3, prove the existence of a joint distribution that is Blackwell dominated by all other joint distributions for the case that there are only two states. We show below that there is a unique joint distribution with this feature and characterize it.}\medskip

Proposition~\ref{extreme_posterior} indicates that the convex hull of the posterior beliefs of the Blackwell worst joint distribution is the same as the convex hull of the union of the posterior beliefs of the marginal distributions.\footnote{This result extends to finite realizations so we postpone it to the extension.} We will use it to figure out the Blackwell worst joint distribution by considering two cases. 

First consider the case where one signal, if it were the only observed signal, strictly Blackwell dominates the other signal, if that signal were the only signal.  Without loss of generality let's assume that expert $A$'s signal  strictly Blackwell dominates expert $B$'s signal. This is the case if and only if observing $s^A_b$ implies a smaller posterior probability of a good state than observing $s^B_b$, and observing $s^A_g$ implies a larger posterior probability of a good state than observing $s^B_g$, i.e.: 
\begin{equation}
\frac{1-\alpha_g}{1-\alpha_g+\alpha_b}\leq \frac{1-\beta_g}{1-\beta_g+\beta_b}\quad  \mbox{ and } \quad \frac{\beta_g}{\beta_g+1-\beta_b}\leq\frac{\alpha_g}{\alpha_g+1-\alpha_b}
\label{dominance_order}
\end{equation}
and at least one inequality is strict.\medskip

Intuitively, the above inequalities say that good news from A is stronger evidence for the good state than good news from B, and bad news from A is also stronger evidence for the bad state than bad news from B. Thus, expert A's signals are uniformly more informative than expert B's. \medskip

\begin{proposition} 
If signal $A$ strictly Blackwell dominates signal $B$, then there is a unique joint distribution that is  strictly Blackwell dominated by all other joint distributions. The probability of disagreement is \emph{not} minimized by this Blackwell worst distribution if and only if both inequalities in \eqref{dominance_order} are strict.
\label{worst_dom}
\end{proposition}

\begin{proof}
To prove the first sentence of the proposition we first display a property that the Blackwell worst joint distribution should satisfy. Then we show that it is the only joint distribution with this property.\medskip

According to \eqref{dominance_order}, the most extreme posterior beliefs of the marginal distributions are induced by the signal realizations \(s^A_g\) and \(s^A_b\). Then Proposition~\ref{extreme_posterior} indicates that, for the Blackwell worst joint distribution, the posterior beliefs of $s^A_g s^B_g$ and $s^A_g s^B_b$ are the same as that of $s^A_g$, and the posterior beliefs of $s^A_b s^B_g$ and $s^A_b s^B_b$ are the same as that of $s^A_b$. The posterior beliefs of $s^A_g s^B_g$ and $s^A_g s^B_b$ being the same as that of $s^A_g$ is equivalent to the existence of $\xi_g \in \left[0,1\right]$ such that 

\begin{gather*}
\mathds{P}\left(s^A_g s^B_g \vert \omega_g\right)=\alpha_g \xi_g\\
\mathds{P}\left(s^A_g s^B_g \vert \omega_b\right)=\left(1-\alpha_b\right) \xi_g\\
\mathds{P}\left(s^A_g s^B_b \vert \omega_g\right)=\alpha_g \left(1-\xi_g\right)\\
\mathds{P}\left(s^A_g s^B_b \vert \omega_b\right)=\left(1-\alpha_b\right) \left(1-\xi_g\right)
\end{gather*}

The posterior beliefs of $s^A_b s^B_g$ and $s^A_b s^B_b$ being the same as that of $s^A_b$ is equivalent to the existence of $\xi_b \in \left[0,1\right]$ such that

\begin{gather*}
\mathds{P}\left(s^A_b s^B_g \vert \omega_g\right)=\left(1-\alpha_g\right) (1-\xi_b)\\
\mathds{P}\left(s^A_b s^B_g \vert \omega_b\right)=\alpha_b (1-\xi_b)\\
\mathds{P}\left(s^A_b s^B_b \vert \omega_g\right)=\left(1-\alpha_g\right) \xi_b\\
\mathds{P}\left(s^A_b s^B_b \vert \omega_b\right)=\alpha_b \xi_b
\end{gather*}

We need to ensure the generated distribution is compatible with the marginal distribution of $s^B$, which indicates

\begin{gather*}
\mathds{P}\left(s^A_g s^B_g \vert \omega_g\right)+\mathds{P}\left(s^A_b s^B_g \vert \omega_g\right)=\alpha_g \xi_g+\left(1-\alpha_g\right) (1-\xi_b)=\beta_g=\mathds{P}\left(s^B_g \vert \omega_g\right)\\
\mathds{P}\left(s^A_g s^B_b \vert \omega_g\right)+\mathds{P}\left(s^A_b s^B_b \vert \omega_g\right)=\alpha_g \left(1-\xi_g\right)+\left(1-\alpha_g\right) \xi_b=1-\beta_g=\mathds{P}\left(s^B_b \vert \omega_g\right)\\
\mathds{P}\left(s^A_g s^B_g \vert \omega_b\right)+\mathds{P}\left(s^A_b s^B_g \vert \omega_b\right)=\left(1-\alpha_b\right) \xi_g+\alpha_b (1-\xi_b)=1-\beta_b=\mathds{P}\left(s^B_g \vert \omega_b\right)\\
\mathds{P}\left(s^A_g s^B_b \vert \omega_b\right)+\mathds{P}\left(s^A_b s^B_b \vert \omega_b\right)=\left(1-\alpha_b\right) \left(1-\xi_g\right)+\alpha_b \xi_b=\beta_b=\mathds{P}\left(s^B_b \vert \omega_b\right)
\end{gather*} These conditions can be written as

\begin{equation}
\begin{pmatrix}
\beta_g & 1-\beta_g\\
1-\beta_b & \beta_b
\end{pmatrix}=\begin{pmatrix}
\alpha_g & 1-\alpha_g\\
1-\alpha_b & \alpha_b
\end{pmatrix}
\begin{pmatrix}
\xi_g & 1-\xi_g\\
1-\xi_b & \xi_b
\end{pmatrix}.
\label{garbling}
\end{equation}

Note that the matrix on the left hand side is the Markov matrix of $s^B$, the first matrix on the right hand side is the Markov matrix of $s^A$, and the second matrix on the right hand side is a garbling matrix.

Observe that the determinant of the first matrix on the right hand side is
\[
\alpha_g \alpha_b-\left(1-\alpha_b\right)\left(1-\alpha_g\right). 
\] It is strictly positive because $\alpha_g>1-\alpha_b$ and $\alpha_b>1-\alpha_g$. Therefore this matrix is invertible, and therefore $\xi_b$ and $\xi_g$ are unique.

As a result,
\begin{align}
\xi_g&=\frac{\alpha_b\beta_g-\left(1-\alpha_g\right)\left(1-\beta_b\right)}{\alpha_g+\alpha_b-1}
\label{eq:xi_g} \\
\xi_b&=\frac{\alpha_g\beta_b-\left(1-\alpha_b\right)\left(1-\beta_g\right)}{\alpha_g+\alpha_b-1}.
\label{eq:xi_b}
\end{align}

To prove the second sentence of the proposition note that the probability of disagreement is \emph{not} minimized by the Blackwell worst joint distribution if and only if both $\xi_g<1$ and $\xi_b<1$ hold. So we need
\begin{gather*}
\frac{\alpha_b\beta_g-\left(1-\alpha_g\right)\left(1-\beta_b\right)}{\alpha_g+\alpha_b-1}<1\\
\frac{\alpha_g\beta_b-\left(1-\alpha_b\right)\left(1-\beta_g\right)}{\alpha_g+\alpha_b-1}<1,
\end{gather*} which is equivalent to
\begin{gather*}
\frac{1-\alpha_g}{1-\alpha_g+\alpha_b}< \frac{1-\beta_g}{1-\beta_g+\beta_b}\\
\frac{\beta_g}{\beta_g+1-\beta_b}<\frac{\alpha_g}{\alpha_g+1-\alpha_b}.
\end{gather*}

\end{proof}

Table \ref{joint2} illustrates the Blackwell worst joint distribution. 
\begin{table}[H]
    \begin{center}
    \setcellgapes{3pt}
    \makegapedcells
 \begin{tabular}{c | *{2}{>{$}w{c}{6em}<{$} |}}
\mcc{}  & \mcc{$s^B_g$}     & \mcc{$s^B_b$}     \\
    \cline{2-3}
$s^A_g$       & \alpha_g\xi_g  & \alpha_g(1-\xi_g) \\
    \cline{2-3}
$s^A_b$       & (1-\alpha_g)(1-\xi_b) & (1-\alpha_g)\xi_b  \\
    \cline{2-3}
\mcc{}  & \mcc[2]{$\omega_g$}
\end{tabular}
    \hskip 15mm
\begin{tabular}{c | *{2}{>{$}w{c}{6em}<{$} |}}
\mcc{}  & \mcc{$s^B_g$}     & \mcc{$s^B_b$}     \\
    \cline{2-3}
$s^A_g$       & (1-\alpha_b)\xi_g & (1-\alpha_b)(1-\xi_g)  \\
    \cline{2-3}
$s^A_b$       & \alpha_b(1-\xi_b)   & \alpha_b\xi_b   \\
    \cline{2-3}
\mcc{}  & \mcc[2]{$\omega_b$}
\end{tabular}
    \end{center}
\captionof{table}{The Blackwell worst joint distribution when signal $A$ Blackwell dominates signal $B$.}
\label{joint2}
\end{table}

The second sentence of Proposition \ref{worst_dom} says that, when both inequalities in \eqref{dominance_order} are strict, the Blackwell worst joint distribution and the distribution that minimizes the probability of disagreement are not the same. In this case,  in the Blackwell worst joint distribution disagreement is incrementally uninformative. The decision maker always only learns from signal $A$. But when the probability of disagreement is minimized, disagreement is incrementally informative. As an example, we consider the case that $\alpha_g>\beta_g$ and $\alpha_b>\beta_b$ hold, which implies (but is not equivalent to) strict inequalities in \eqref{dominance_order}. In this case disagreement is minimized when $d_g=\alpha_g-\beta_g$, and $d_b=\alpha_b-\beta_b$. This corresponds to the distribution shown in Table~\ref{joint3}.\medskip

\begin{table}[h]
    \begin{center}
    \setcellgapes{3pt}
    \makegapedcells
\begin{tabular}{c | *{2}{>{$}w{c}{6em}<{$} |}}
\mcc{}  & \mcc{$s^B_g$}     & \mcc{$s^B_b$}     \\
    \cline{2-3}
$s^A_g$       & \beta_g & \alpha_g-\beta_g \\
    \cline{2-3}
$s^A_b$       & 0   & 1-\alpha_g\\
    \cline{2-3}
\mcc{}  & \mcc[2]{$\omega_g$}
\end{tabular}
    \hskip 15mm
\begin{tabular}{c | *{2}{>{$}w{c}{6em}<{$} |}}
\mcc{}  & \mcc{$s^B_g$}     & \mcc{$s^B_b$}     \\
    \cline{2-3}
$s^A_g$       & 1-\alpha_b & 0 \\
    \cline{2-3}
$s^A_b$       &  \alpha_b-\beta_b   & \beta_b   \\
    \cline{2-3}
\mcc{}  & \mcc[2]{$\omega_b$}
\end{tabular}
    \end{center}
\captionof{table}{Minimizing the probability of disagreement when $\alpha_g>\beta_g$ and $\alpha_b>\beta_b$ and therefore signal $A$ strictly Blackwell dominates signal $B$.}
\label{joint3}
\end{table}
 
Intuitively, the joint distribution in Table~\ref{joint3} corresponds to the case in which expert $B$ disagrees with expert $A$ if and only if expert $A$ is right. By contrast, the joint distribution in Table~\ref{joint2} corresponds to the case in which expert $B$'s disagreement with expert $A$ is independent of the true state. Paradoxically, if expert $B$ disagrees with expert $A$ if and only if expert $A$ is right, then expert $B$ adds information: when the two experts disagree, the true state is revealed. When they agree, some uncertainty about the true state remains.\medskip

It remains to consider the situation in which neither of the two signals strictly Blackwell dominates the other. The case in which both signals are identical is easy to deal with. If signals are not identical, then it is without loss of generality to consider the case that:
\begin{equation}
\frac{1-\beta_g}{1-\beta_g+\beta_b}<\frac{1-\alpha_g}{1-\alpha_g+\alpha_b}\quad  \mbox{ and } \quad \frac{\beta_g}{\beta_g+1-\beta_b}<\frac{\alpha_g}{\alpha_g+1-\alpha_b}.
\label{incomparable_order}
\end{equation}

Intuitively, the above inequalities say that good news from expert $A$ is stronger evidence that the state is good than good news from expert $B$, in the sense that it moves the  belief further away from the prior, and on the other hand bad news from expert $B$ is stronger evidence that the state is bad than bad news from expert $A$. Expert $A$ is specialized in good news, and expert $B$ is specialized in bad news.\medskip

We show in Appendix \ref{algebra} that the above inequality implies that $\alpha_g<\beta_g$ and $\alpha_b>\beta_b$. This implies that the lower bound of $d_g$ is 0 and the lower bound of $d_b$ is $\alpha_b-\beta_b$. Thus, the joint distribution that minimizes the probability of disagreement is the one displayed in Table~\ref{joint4}. 

\begin{table}[h]
    \begin{center}
    \setcellgapes{3pt}
    \makegapedcells
\begin{tabular}{c | *{2}{>{$}w{c}{6em}<{$} |}}
\mcc{}  & \mcc{$s^B_g$}     & \mcc{$s^B_b$}     \\
    \cline{2-3}
$s^A_g$       & \alpha_g & 0 \\
    \cline{2-3}
$s^A_b$       & \beta_g-\alpha_g   & 1-\beta_g  \\
    \cline{2-3}
\mcc{}  & \mcc[2]{$\omega_g$}
\end{tabular}
    \hskip 15mm
\begin{tabular}{c | *{2}{>{$}w{c}{6em}<{$} |}}
\mcc{}  & \mcc{$s^B_g$}     & \mcc{$s^B_b$}     \\
    \cline{2-3}
$s^A_g$       & 1-\alpha_b & 0  \\
    \cline{2-3}
$s^A_b$       &  \alpha_b-\beta_b   & \beta_b  \\
    \cline{2-3}
\mcc{}  & \mcc[2]{$\omega_b$}
\end{tabular}
    \end{center}
\captionof{table}{Minimizing the probability of disagreement when neither signal strictly Blackwell dominates the other.}
\label{joint4}
\end{table}

In this joint distribution, it is never the case that expert $B$ suggests the state is bad when expert $A$ suggests it is good, and expert $A$ never suggests that the state is good when expert $B$ suggests it is bad. Intuitively, no expert ever disagrees with the other on the state on which the other can obtain the stronger evidence. Our next result implies that the joint distribution displayed in Table \ref{joint4} is also the Blackwell worst joint distribution. 

\begin{proposition} 
If neither of the two signals strictly Blackwell dominates the other, then there is a unique Blackwell worst joint distribution. It minimizes the probability of disagreement. 
\label{worst_incomparable}
\end{proposition}

\begin{proof}
When signals $A$ and $B$ have identical marginal distributions it is obvious that the joint distribution where the two signals are perfectly correlated is Blackwell dominated by all other joint distributions. One can prove that it is the only distribution with this property using the same argument as in the proof of Proposition \ref{worst_dom}. We therefore focus  in this proof on the case that the signals are not identical, and, without loss of generality, that (\ref{incomparable_order}) holds.\medskip

According to \eqref{incomparable_order}, the most extreme posterior beliefs of the marginal distributions are induced by the signal realizations \(s^A_g\) and \(s^B_b\). Then Proposition~\ref{extreme_posterior} indicates that, for the Blackwell worst joint distribution, the posterior beliefs of $s^A_g s^B_g$ and $s^A_g s^B_b$ are the same as that of $s^A_g$, and the posterior beliefs of $s^A_g s^B_b$ and $s^A_b s^B_b$ are the same as that of $s^B_b$.

The posterior beliefs of $s^A_g s^B_g$ and $s^A_g s^B_b$ being the same as that of $s^A_g$ is equivalent to the existence of $\xi_g \in \left[0,1\right]$ such that 

\begin{gather*}
\mathds{P}\left(s^A_g s^B_g \vert \omega_g\right)=\alpha_g \xi_g\\
\mathds{P}\left(s^A_g s^B_g \vert \omega_b\right)=\left(1-\alpha_b\right) \xi_g\\
\mathds{P}\left(s^A_g s^B_b \vert \omega_g\right)=\alpha_g \left(1-\xi_g\right)\\
\mathds{P}\left(s^A_g s^B_b \vert \omega_b\right)=\left(1-\alpha_b\right) \left(1-\xi_g\right)
\end{gather*}

The posterior beliefs of $s^A_g s^B_b$ and $s^A_b s^B_b$ being the same as that of $s^B_b$ is equivalent to the existence of $\xi_b \in \left[0,1\right]$ such that 

\begin{gather*}
\mathds{P}\left(s^A_g s^B_b \vert \omega_g\right)=\left(1-\beta_g\right) (1-\xi_b)\\
\mathds{P}\left(s^A_g s^B_b \vert \omega_b\right)=\beta_b (1-\xi_b)\\
\mathds{P}\left(s^A_b s^B_b \vert \omega_g\right)=\left(1-\beta_g\right) \xi_b\\
\mathds{P}\left(s^A_b s^B_b \vert \omega_b\right)=\beta_b \xi_b
\end{gather*}

We need to ensure the generated distribution is consistent in the following sense:

\begin{gather*}
\mathds{P}\left(s^A_g s^B_b \vert \omega_g\right)=\alpha_g \left(1-\xi_g\right)=\left(1-\beta_g\right) (1-\xi_b)\\
\mathds{P}\left(s^A_g s^B_b \vert \omega_b\right)=\left(1-\alpha_b\right) \left(1-\xi_g\right)=\beta_b (1-\xi_b)
\end{gather*} These conditions can be written as
\begin{equation}
\begin{pmatrix}
\alpha_g & 1-\beta_g \\
1-\alpha_b & \beta_b
\end{pmatrix}=
\begin{pmatrix}
\alpha_g & 1-\beta_g \\
1-\alpha_b & \beta_b
\end{pmatrix}
\begin{pmatrix}
\xi_g & 1-\xi_g \\
1-\xi_b & \xi_b
\end{pmatrix} 
\end{equation}

Observe that the determinant of the first matrix on the right hand side is
\[
\alpha_g \beta_b-\left(1-\alpha_b\right)\left(1-\beta_g\right). 
\] It is strictly positive because $\alpha_g>1-\alpha_b$ and $\beta_b>1-\beta_g$. Therefore this matrix is invertible, and therefore $\xi_b$ and $\xi_g$ are unique.

As a result,
\begin{gather*}
\xi_g=1\\
\xi_b=1.
\end{gather*}
\end{proof}

The intuition for why the Blackwell worst distribution minimizes disagreement in this case is as follows. For the marginal distributions in the case where neither signal strictly Blackwell dominates the other, the strongest evidence for the good state comes from expert \(A\) observing good news, and the strongest evidence for the bad state comes from expert \(B\) observing bad news. Now suppose the joint realization \(s_g^A s_b^B\) had positive probability. Conditional on expert \(A\) observing good news, the additional observation of expert \(B\)'s signal induces a mean preserving spread. If this mean preserving spread were non-degenerate, there would be  a posterior more extreme than expert \(A\)'s good-news posterior. But Proposition~\ref{extreme_posterior} implies that no posterior induced by the Blackwell worst joint distribution can be more extreme than the extreme posteriors of the marginal distributions. Hence the mean preserving spread must be degenerate: the posterior after \(s_g^A s_b^B\) must equal the posterior after expert \(A\)'s good news alone. By the same argument, the posterior after \(s_g^A s_b^B\) must also equal the posterior after expert \(B\)'s bad news alone. But these two posteriors differ. Hence \(s_g^A s_b^B\) must have probability zero. This eliminates one of the two possible disagreements, and the remaining disagreement is thus also at its minimum feasible level. In the case in which one signal strictly Blackwell dominates the other, the extreme posterior beliefs of the marginal distributions come from the same expert, so this mechanism is absent.

\vskip 1cm 

\section{Blackwell Improvements of Conditional Independence}
\label{BlackwellImprovements}

Not every joint distribution compatible with the given marginals is necessarily feasible in practice. Therefore, rather than focusing only on the Blackwell bound, we also study how a given joint distribution can be improved in the Blackwell order in this section. We focus on the conditionally independent distribution but some results extend to other distributions. The conditionally independent distribution is a benchmark case frequently adopted in the literature. It is strictly Blackwell dominated, suggesting that an ``independent second opinion'' need not be the most informative arrangement, despite its conventional appeal.

\begin{center}
\begin{figure}[h]
\includegraphics[width=9cm]{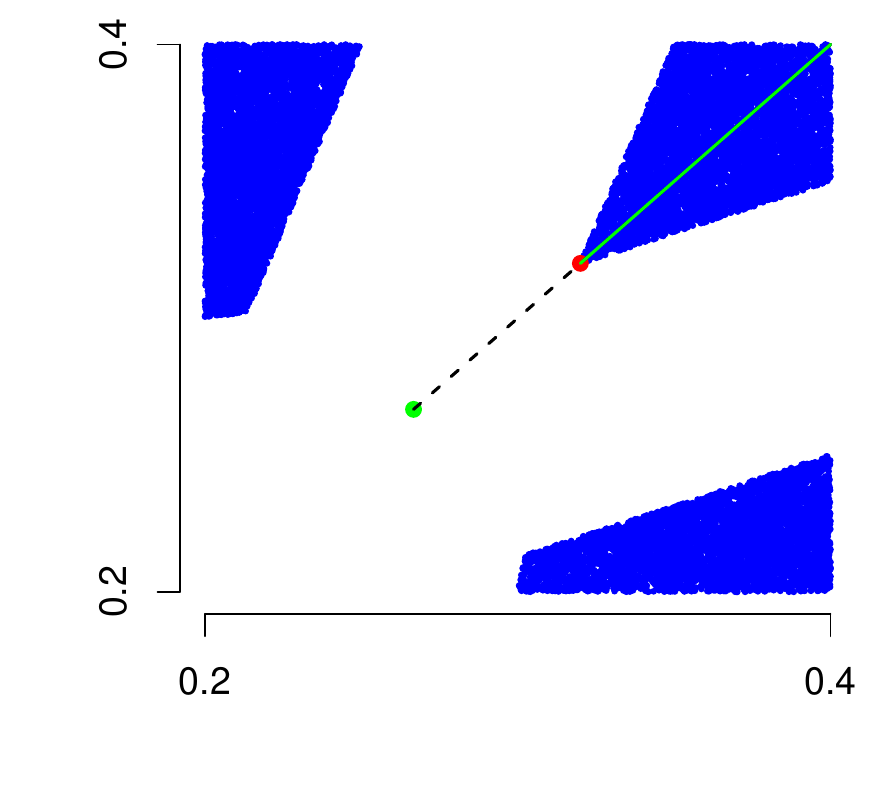}
\caption{Upper contour set of the conditionally independent joint distribution with $\alpha_g=\alpha_b=0.8$ and $\beta_g=\beta_b=0.6$.}
\label{UpperContour1}
\end{figure}
\end{center}

\begin{center}
\begin{figure}[h]
\includegraphics[width=9cm]{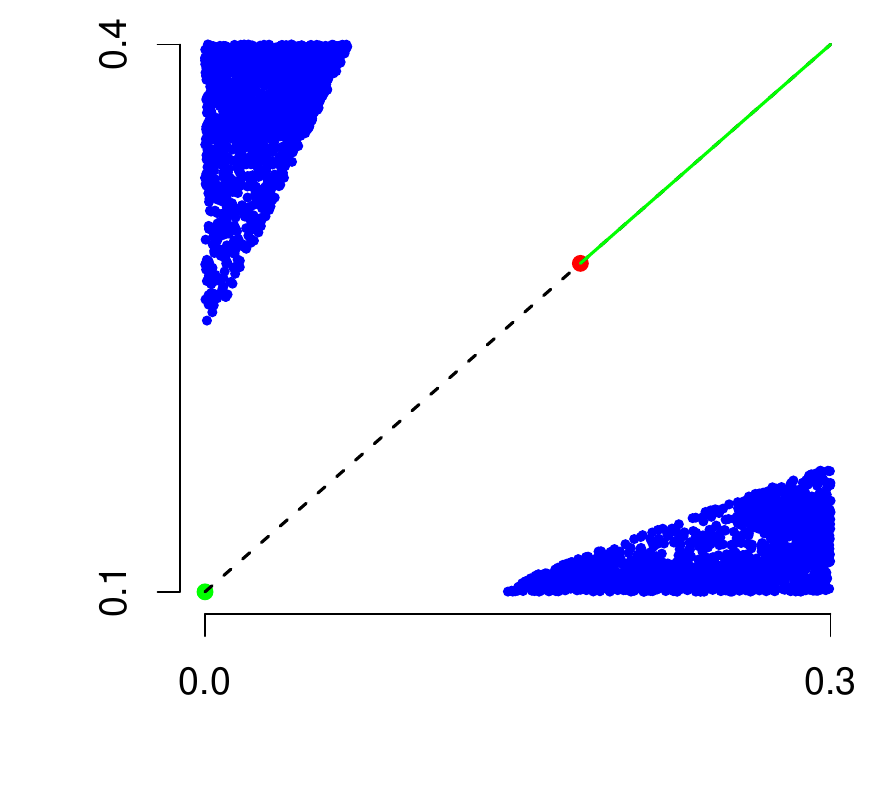}
\caption{Upper contour set of the conditionally independent joint distribution with $\alpha_g=0.6$, $\alpha_b=0.7$, $\beta_g=0.7$, $\beta_b=0.6$.}
\label{UpperContour2}
\end{figure}
\end{center}

To gain insight into which joint distributions Blackwell dominate the conditionally independent distribution, we draw Figures~\ref{UpperContour1} and~\ref{UpperContour2}, which correspond to the cases of Blackwell‑comparable and Blackwell‑incomparable marginal signals, respectively. We determined these upper contour sets numerically. We show the parameter pair that corresponds to conditional independence as a red dot. The upper contour set for the conditionally independent distribution is indicated in blue. The Blackwell worst distribution is indicated in green. The green line starts at the red dot and extends beyond it in the direction away from the green dot.

The figures illustrate that the upper contour set comprises joint distributions of two kinds. The first,  exemplified by green lines to the upper right of the conditionally independent distribution, are those with more frequent disagreement in both states. The second, shown as blue dots to the upper left or lower right, are those with more frequent disagreement in one state but less frequent disagreement in the other. Below we analyze these two kinds respectively.

\subsection{Increasing Disagreement in Both States}

For the first kind, we have the following result, which applies not only to the conditionally independent distribution. 

\begin{proposition}
\label{MovingAway}
Denote by $\left(d_g^*, d_b^*\right)$ the parameters of the Blackwell-worst joint distribution. For any joint signal distribution corresponding to parameters $\left(d_g, d_b\right)\neq \left(d_g^*, d_b^*\right)$, and for all $\varepsilon>0$ such that the parameters 
\[
(d_g',d_b')\equiv \left(d_g+\varepsilon\left(d_g- d_g^*\right), d_b+\varepsilon\left(d_b- d_b^*\right)\right)
\]
satisfy inequality \eqref{range}, the joint distribution corresponding to $(d_g', d_b')$ strictly Blackwell dominates the joint distribution corresponding to $\left(d_g, d_b\right)$.
\end{proposition}

This result extends to general signal distributions, not limited to joint signal distributions; it follows from Lemma~\ref{PointingAway} in Appendix~\ref{general}.

An obvious but important corollary to Proposition \ref{MovingAway} is this: 

\begin{corollary}
Every joint distribution that corresponds to disagreement probabilities $(d_g,d_b)\in (\underline d_g, \bar d_g)\times (\underline d_b, \bar d_b)$ is strictly Blackwell dominated.
\label{EverythingDominated}
\end{corollary}

The argument for this result is simple: If a joint distribution corresponds to an interior pair $(d_g,d_b)$, and does \emph{not} correspond to the Blackwell worst joint distribution, then it is strictly Blackwell dominated by a distribution as described in Proposition \ref{MovingAway} if one chooses $\varepsilon$ in that proposition small enough. If a joint distribution that corresponds to an interior pair $(d_g,d_b)$ is, on the other hand, the (uniquely) Blackwell worst joint distribution then it is strictly Blackwell dominated because it is the only Blackwell worst joint distribution.\medskip

Corollary \ref{EverythingDominated} is mathematically obvious, following Proposition \ref{MovingAway}, but it is also surprising because the Blackwell order is, in general, regarded as ``very incomplete.'' Yet, in our setting, almost everything is Blackwell dominated.\medskip

Next we illustrate that given the conditional independent distribution, the operation in Proposition~\ref{MovingAway} increases disagreement in both states. To show this, we just need to show the conditionally independent joint distribution has more disagreement than the Blackwell worst joint distribution in both states. The joint distribution of signals under conditional independence is shown in Table \ref{ConditionallyIndependent}. Note that in all cases the conditionally independent distribution is not Blackwell worst.\medskip 

\begin{table}[h]
    \begin{center}
    \setcellgapes{3pt}
    \makegapedcells
\begin{tabular}{c | *{2}{>{$}w{c}{6.3em}<{$} |}}
\mcc{}  & \mcc{$s^B_g$}     & \mcc{$s^B_b$}     \\
    \cline{2-3}
$s^A_g$       & \alpha_g\beta_g  & \alpha_g(1-\beta_g) \\
    \cline{2-3}
$s^A_b$       & (1-\alpha_g)\beta_g   & (1-\alpha_g)(1-\beta_g) \\
    \cline{2-3}
\mcc{}  & \mcc[2]{$\omega_g$}
\end{tabular}
    \hskip 15mm
\begin{tabular}{c | *{2}{>{$}w{c}{6.3em}<{$} |}}
\mcc{}  & \mcc{$s^B_g$}     & \mcc{$s^B_b$}     \\
    \cline{2-3}
$s^A_g$       & (1-\alpha_b)(1-\beta_b)& (1-\alpha_b)\beta_b  \\
    \cline{2-3}
$s^A_b$       &  \alpha_b(1-\beta_b)   & \alpha_b\beta_b   \\
    \cline{2-3}
\mcc{}  & \mcc[2]{$\omega_b$}
\end{tabular}
    \end{center}
\captionof{table}{Conditionally independent signals.}
\label{ConditionallyIndependent}
\end{table}

When the marginal distributions are Blackwell incomparable, Proposition~\ref{worst_incomparable} implies that the Blackwell worst distribution has \(d_g=0\) and \(d_b=\alpha_b-\beta_b\). The conditionally independent distribution has \(d_g=\alpha_g(1-\beta_g)>0\) and \(d_b=\alpha_b(1-\beta_b)>\alpha_b-\beta_b\). Hence the conditionally independent distribution has strictly more disagreement in both states than the Blackwell worst distribution.

We next consider the case in which the marginal distributions are Blackwell comparable. Here the Blackwell worst distribution has \(d_g=\alpha_g(1-\xi_g)\) and \(d_b=\alpha_b(1-\xi_b)\), whereas the conditionally independent distribution has \(d_g=\alpha_g(1-\beta_g)\) and \(d_b=\alpha_b(1-\beta_b)\). Based on \eqref{eq:xi_g} and \eqref{eq:xi_b}, an elementary calculation shows that \(\beta_g<\xi_g\) and \(\beta_b<\xi_b\). Hence the conditionally independent distribution has strictly larger \(d_g\) and \(d_b\), and therefore strictly more disagreement in both states, than the Blackwell worst distribution.

Finally, we illustrate that the operation in Proposition~\ref{MovingAway} makes the agreement provide \emph{stronger evidence}, in the sense that it moves the decision maker's belief more, than under conditional independence. On the one hand, no matter whether the marginal distributions are Blackwell comparable or not, in the Blackwell worst joint distribution, the posterior beliefs under agreement are identical to the posterior beliefs that would be obtained by observing only the corresponding realization of the expert who is better at predicting that type of news. On the other hand, in the conditionally independent distribution, the posterior beliefs under agreement are more extreme than the posterior beliefs that would be obtained by observing only the corresponding realization of the expert who is better at predicting that type of news. That is, the posterior beliefs of agreement in the conditionally independent distribution are more extreme than those in the Blackwell worst joint distribution. As a result, the operation in Proposition~\ref{MovingAway} makes the posterior beliefs of agreement even more extreme.

\subsection{Increasing Disagreement in One State while Decreasing it in the Other State}

Figures \ref{UpperContour1} and \ref{UpperContour2} indicate that joint distributions characterized by disagreement probabilities in the bottom right and top left corner of the parameter space strictly Blackwell dominate conditionally independent signals. To obtain intuition for this, we now display the joint distribution that corresponds to the bottom right corner when $\alpha_g=\alpha_b=\beta_g=\beta_b=0.5$, that is, when signals $A$ and $B$, each by itself, are uninformative.\footnote{We find this case useful as an illustrative example even though it violates inequality (\ref{PosteriorNormalization1}).} The bottom right corner of the parameter space then corresponds to the disagreement probabilities $d_g=0.5$ and $d_b=0$. The corresponding joint distribution of signals is in Table \ref{encryption}.\medskip

\begin{table}[h]
    \begin{center}
    \setcellgapes{3pt}
    \makegapedcells
\begin{tabular}{c | *{2}{>{$}w{c}{6em}<{$} |}}
\mcc{}  & \mcc{$s^B_g$}     & \mcc{$s^B_b$}     \\
    \cline{2-3}
$s^A_g$       & 0  & 0.5 \\
    \cline{2-3}
$s^A_b$       & 0.5   & 0  \\
    \cline{2-3}
\mcc{}  & \mcc[2]{$\omega_g$}
\end{tabular}
    \hskip 15mm
\begin{tabular}{c | *{2}{>{$}w{c}{6em}<{$} |}}
\mcc{}  & \mcc{$s^B_g$}     & \mcc{$s^B_b$}     \\
    \cline{2-3}
$s^A_g$       & 0.5 & 0  \\
    \cline{2-3}
$s^A_b$       &  0  & 0.5   \\
    \cline{2-3}
\mcc{}  & \mcc[2]{$\omega_b$}
\end{tabular}
    \end{center}
\captionof{table}{An example of learning from the state-dependent pattern of disagreement (\(\alpha_g=\alpha_b=\beta_g=\beta_b=0.5\), \(d_g=0.5\), \(d_b=0\)).}
\label{encryption}
\end{table}

In Table \ref{encryption} the joint signal is completely informative, i.e. after observing the realization of the joint signal the decision maker knows the true state with certainty, even though each of the two signals by itself is uninformative. Specifically, if the two signal realizations disagree, then the decision maker knows that the state is $\omega_g$ whereas if the two signal realizations agree, then the decision maker knows that the state is $\omega_b$.\footnote{Table \ref{encryption} is an example of what is known in cryptography as a ``secret sharing algorithm'' \citep[see e.g.][] {Shamir1979}.}\medskip

The reason why joint distributions that correspond to parameter values in the top left and bottom right corners potentially strictly Blackwell dominate conditionally independent signals thus contrasts with the reason why joint distributions referred to in Proposition \ref{MovingAway} strictly Blackwell dominate conditionally independent signals: In Proposition \ref{MovingAway} frequent disagreement raised Blackwell informativeness because it made agreement induce larger changes in the decision maker's beliefs, but not because disagreement itself carried more information. By contrast, when considering joint distributions related to the one in Table \ref{encryption}, we find that strict Blackwell improvements occur because the decision maker learns from whether or not the experts disagree more than the decision maker learns from the content of their advice.\medskip

We generalize these observations in the following proposition that says that if signals are by themselves sufficiently uninformative, then the joint signal that corresponds to the case that one disagreement probability is close to its upper bound whereas the other is close to its lower bound strictly Blackwell dominates the signal obtained from conditional independence. For simplicity we state the proposition only for the case that $d_g$ is close to its upper bound and $d_b$ is close to its lower bound. Proposition \ref{Disagreement} demonstrates the robustness of the example displayed in Table \ref{encryption}. The examples in Figures \ref{UpperContour1} and \ref{UpperContour2} show that the marginal signals don't have to be ``extremely uninformative,'' and the disagreement probabilities don't have to be ``extremely'' close to their bounds. 

\begin{proposition}
There exists an $\bar \varepsilon>0$ such that for every $\varepsilon$ with $0<\varepsilon<\bar \varepsilon$ there exists a $\bar \delta$ such that for every $\delta$ with $0<\delta<\bar \delta$ the following is true. If: 
\[
(\alpha_g,\alpha_b,\beta_g,\beta_b)\in [0.5-\varepsilon, 0.5+\varepsilon]^4,
\]
and if: 
\[
(d_g,d_b)\in (\bar d_g-\delta, \bar d_g)\times  (\underline d_b, \underline d_b+\delta),
\]
then the joint distribution corresponding to $(d_g,d_b)$ strictly Blackwell dominates the joint distribution corresponding to conditional independence. 
\label{Disagreement}
\end{proposition}

The proof of the proposition is in Appendix \ref{disagreement_proof}.

\vskip 1cm

\section{Strictly Blackwell Undominated Joint Distributions}
\label{BlackwellUndominated}

We say that a joint signal distribution is ``strictly Blackwell undominated'' if it is not strictly Blackwell dominated by any other joint signal distribution. In this section we provide results about joint signal distributions that are strictly Blackwell undominated. Whereas, as we showed in Section \ref{BlackwellWorst}, there is always a unique Blackwell worst distribution there may be typically multiple strictly Blackwell undominated joint distributions. \medskip  

Corollary \ref{EverythingDominated} implies that only the sides of the rectangle of admissible parameters are candidates for the strictly Blackwell undominated joint signal distributions. We first provide a complete characterization of the strictly Blackwell undominated joint distributions under a special condition. We then derive more general conditions under which some of these distributions remain undominated. \medskip


\begin{proposition}
Suppose $\alpha_g=\alpha_b=\beta_g=\beta_b=\gamma$. Then $\underline d_g=\underline d_b\equiv \underline d=0$ and $\bar d_g=\bar d_b\equiv \bar d=1-\gamma$. If $\gamma\in \left(1/2, 3/4\right]$, then the set of strictly Blackwell undominated joint signal distributions is $\left\{\left(\bar d, \underline d\right), \left(\underline d, \bar d\right)\right\}$. If $\gamma \in \left(3/4,1\right)$, then the set of strictly Blackwell undominated joint signal distributions is $\left\{\left(\bar d, \underline d\right), \left(\underline d, \bar d\right)\right\} \cup \left\{\left(d_g, d_b\right)\vert \left(d_g-\bar d\right)\left(d_b-\bar d\right)=0, d_g>\tilde{d}, d_b>\tilde{d}\right\}$ with $\tilde{d}=\frac{2\left(1-\gamma\right)}{2\gamma-1}\bar d$.
\label{symmetric}
\end{proposition}

The proof is in Appendix~\ref{SymmetricProof}.

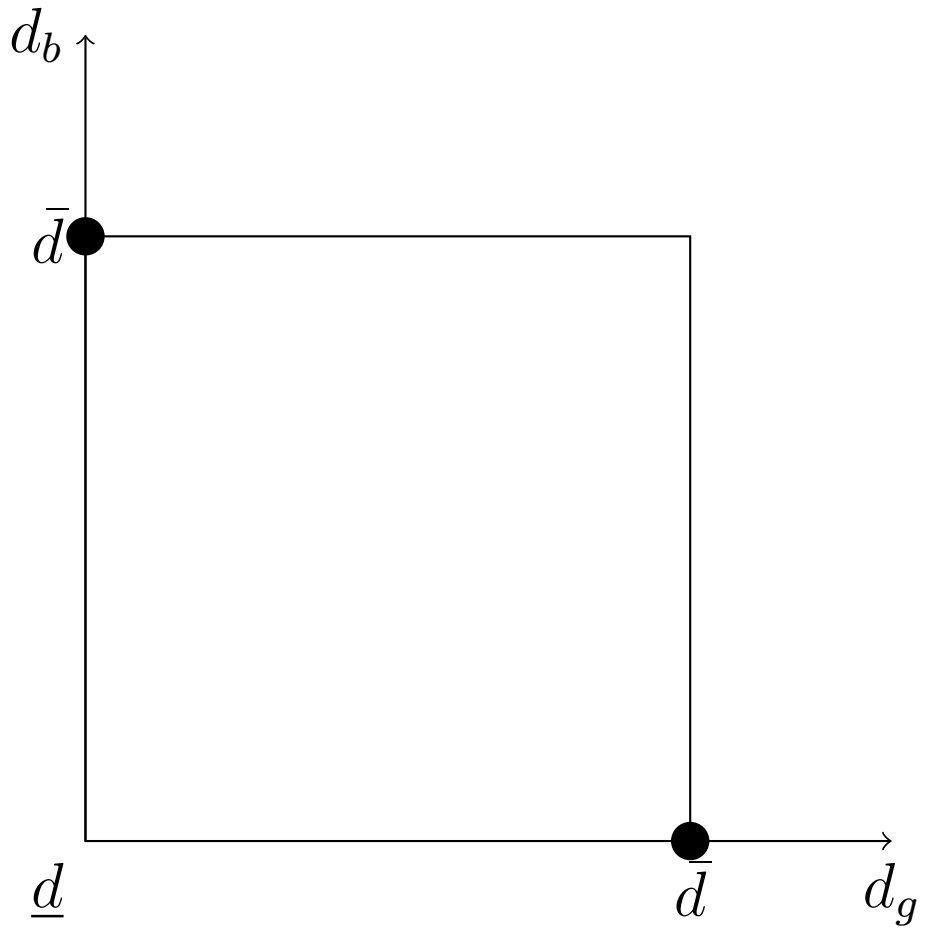
\begin{figure}[H]
\centering

\begin{tikzpicture}[xscale=12,yscale=12]
\draw [<->] (0,4/9)--(0,0)--(4/9,0);

\draw (0,0)--(0, 1/3)--(1/3,1/3)--(1/3,0);

\node [below] at (4/9,0) {$d_g$};
\node [left] at (0,4/9) {$d_b$};





\draw [fill,black] (0,1/3) circle [radius=0.01];


\draw [fill,black] (1/3,0) circle [radius=0.01];





\node [below] at (1/3,0) {$\bar d$};

\node [below left] at (0,0) {$\underline{d}$};

\node [left] at (0,1/3) {$\bar d$};

\end{tikzpicture}

\caption{The strictly Blackwell undominated joint signal distributions when $\gamma \in \left(\frac{1}{2}, \frac{3}{4}\right]$.}
\label{pure1}

\end{figure}

\begin{figure}[H]
\centering

\begin{tikzpicture}[xscale=12,yscale=12]
\draw [<->] (0,4/9)--(0,0)--(4/9,0);

\draw (0,0)--(0, 1/3)--(1/3,1/3)--(1/3,0);

\node [below] at (4/9,0) {$d_g$};
\node [left] at (0,4/9) {$d_b$};





\draw [fill,black] (0,1/3) circle [radius=0.01];


\draw [fill,black] (1/3,0) circle [radius=0.01];





\node [below] at (1/3,0) {$\bar d$};

\node [below left] at (0,0) {$\underline{d}$};

\node [left] at (0,1/3) {$\bar d$};

\draw [line width=0.1cm] (2/9,1/3)--(1/3, 1/3);

\draw [line width=0.1cm] (1/3,2/9)--(1/3, 1/3);

\draw [fill=white] (2/9,1/3) circle [radius=0.01];

\node [above] at (2/9,1/3) {$\tilde d$};

\draw [fill=white] (1/3,2/9) circle [radius=0.01];

\node [right] at (1/3,2/9) {$\tilde d$};

\draw [fill,black] (1/3,1/3) circle [radius=0.01];

\end{tikzpicture}

\caption{The strictly Blackwell undominated joint signal distributions when $\gamma \in \left(\frac{3}{4}, 1\right)$.}
\label{pure2}

\end{figure}
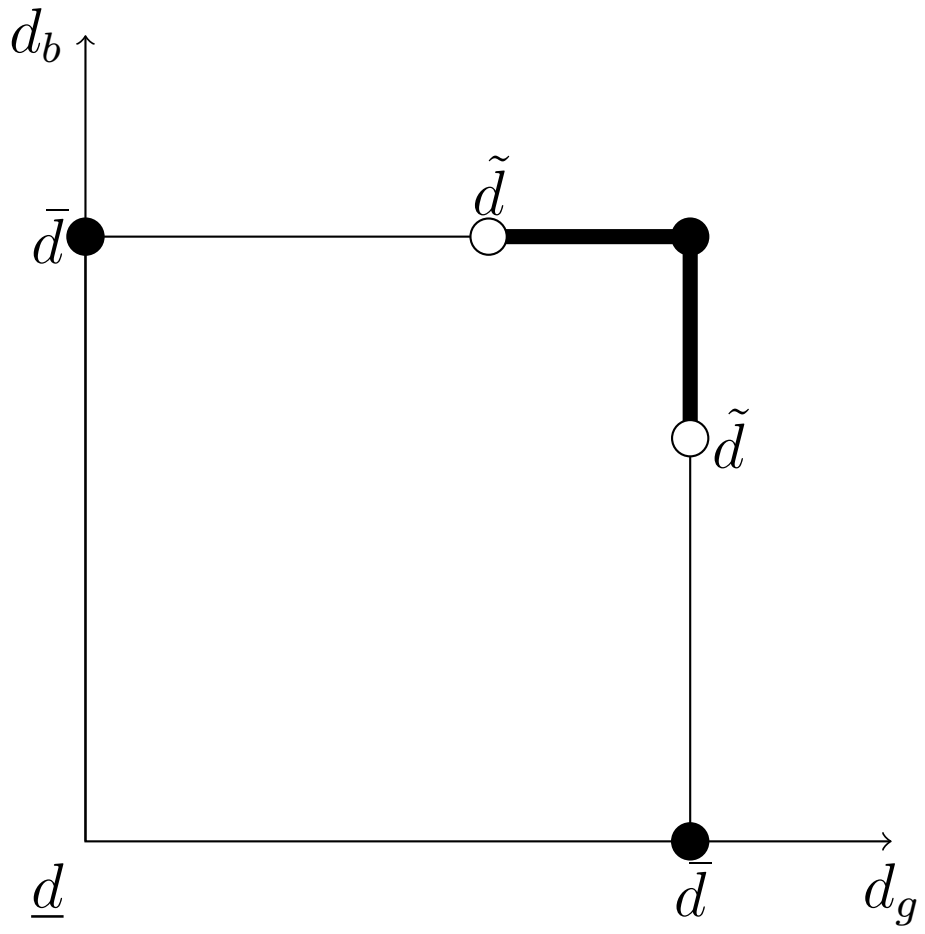

Proposition~\ref{symmetric} indicates that when the marginal distributions are sufficiently uninformative, the distribution in which the parameters \(d_g\) and \(d_b\) are both set to their maximal feasible values is not strictly Blackwell undominated. To see this, consider again the extreme example where \(\alpha_g=\alpha_b=\beta_g=\beta_b=0.5\). In this example, if \(d_g\) and \(d_b\) are maximized, disagreement occurs with probability 1 in both states, but disagreement is uninformative: each of the two disagreement realizations \(s_g^A s_b^B\) and \(s_b^A s_g^B\) has the same probability in the two states. This joint signal probability distribution is clearly strictly Blackwell dominated. When the marginal distributions are very informative, however, the joint distribution that maximizes \(d_g\) and \(d_b\) is generically strictly Blackwell undominated. The proof of the following proposition is in Appendix~\ref{HighInfoProof}.

\begin{proposition} 
If
\[
(\alpha_g,\alpha_b,\beta_g,\beta_b)\in (2/3, 1)^4,
\]
and 
\[
\left(\alpha_g-\beta_g\right)\left(\alpha_b-\beta_b\right)\neq 0,
\]
then the joint distribution with parameters $d_g=\bar d_g$ and $d_b=\bar d_b$ is strictly Blackwell undominated. 
\label{high_info}
\end{proposition}  

Proposition~\ref{symmetric} also shows that, in the symmetric case, the two corners in which one disagreement probability is maximized and the other is minimized are strictly Blackwell undominated. We next ask whether these two corners remain strictly Blackwell undominated under more general parameter values. Part (i) of the following proposition shows that regardless of parameter values at least one of these joint distributions is strictly Blackwell undominated. We also provide in part (ii) of the proposition sufficient conditions for both joint distributions to be strictly Blackwell undominated. We focus for simplicity on the case in which the conditional probabilities that each expert's signal realization is correct are sufficiently high:
$\alpha_g,\beta_g,\alpha_b,\beta_b>0.5$. In this case generically both joint distributions are Blackwell undominated. The proof of the following result is in Appendix \ref{TwoCornersProof}. 

\begin{proposition}
 (i) At least one of the two joint signal distributions corresponding to $d_g=\underline d_g$ and $d_b=\bar d_b$ and corresponding to $d_g=\bar d_g$ and $d_b=\underline d_b$ is strictly  Blackwell undominated. 

(ii) If
\[
\left(\alpha_g,\alpha_b,\beta_g,\beta_b\right)\in \left(0.5, 1\right)^4,
\]
and 
\[
\left(\alpha_g-\beta_g\right)\left(\alpha_b-\beta_b\right)\neq 0,
\]
then the two joint signal distributions corresponding to $d_g=\underline d_g$ and $d_b=\bar d_b$ and corresponding to $d_g=\bar d_g$ and $d_b=\underline d_b$ are \emph{both} strictly Blackwell undominated. 
\label{twocorners}
\end{proposition}

\vskip 1cm

\section{Extensions}
\label{extensions}

We now generalize our model by allowing the state space \(\Omega\) and the signal realization spaces \(S^A\) and \(S^B\) to be arbitrary finite sets, with $|\Omega|,|S^A|,|S^B|\geq 2$. We maintain the uniform prior over \(\Omega\). For each expert \(i\in\{A,B\}\), let \(P^i\) denote the Markov matrix of the expert's marginal signal, with rows indexed by states and columns indexed by signal realizations in \(S^i\). For simplicity, we assume that both marginal conditional distributions have full support. Let \(\mathcal D\) denote the set of all joint distributions \[ P:\Omega\to\Delta(S^A\times S^B) \] that are compatible with the given marginal distributions \(P^A\) and \(P^B\), where \(\Delta(S^A\times S^B)\) denotes the set of all probability distributions over \(S^A\times S^B\).

\subsection{Finite States and Finite Signal Realizations}

In Proposition~\ref{worst_dom}, the uniqueness of the Blackwell worst joint distribution hinges on the full rank of the Markov matrix of the dominating marginal distribution. We can relax this condition to full column rank\footnote{Propositions~\ref{distinct} and \ref{two_full} in Appendix~\ref{appendix_rank} provide economic interpretation of full column rank.}.

\begin{proposition}
If signal $A$ strictly Blackwell dominates signal $B$, and $P^A$ has full column rank, then the garbling joint distribution is the unique Blackwell worst joint distribution.
\label{fullrank_unique}
\end{proposition}

The proof is in Appendix~\ref{fullrank_unique_proof}.

\subsection{Two States and Finite Signal Realizations}

Now we focus on the case with two states, while allowing arbitrary finite signal realization spaces. \medskip

\begin{proposition}
The convex hull of the posterior beliefs of the Blackwell worst joint distribution is the same as the convex hull of the union of the posterior beliefs of the marginal distributions.
\label{extreme_posterior}
\end{proposition}

The proof is in Appendix~\ref{extreme_posterior_Proof}. We have used this result to prove Propositions~\ref{worst_dom} and \ref{worst_incomparable}. It indicates that the Blackwell worst joint distribution does not push posterior beliefs beyond the range already generated by the marginal signals. \medskip

For \(P\in\mathcal D\), \(\hat S\subseteq S^A\times S^B\), and \(\omega\in\Omega\), let \(P(\omega)(\hat S)\) denote the probability that \(P\) assigns in state \(\omega\) to the joint signal realizations in \(\hat S\). If \(P(\omega)(\hat S)>0\) for every \(\omega\in\Omega\), let \(P|_{\hat S}\) denote the joint distribution with realization space \(\hat S\) such that, in every state \(\omega\), \(P|_{\hat S}(\omega)\) is the conditional distribution of \(P(\omega)\) on \(\hat S\).

Proposition \ref{decomposition} provides a way to extend the Blackwell-improvement results obtained under binary signal realizations to settings with larger signal realization spaces, as formalized in the following corollary.

\begin{corollary}
\label{2x2Impovement}
Suppose $P,\hat P\in \mathcal{D}$, and suppose $s^A_1,s^A_2\in S^A$ with $s^A_1\neq s^A_2$ and $s^B_1,s^B_2\in S^B$ with $s^B_1\neq s^B_2$. If  
\begin{itemize}
\item[(i)] $P(\omega)(\{s^A_1, s^A_2\}\times \{s^B_1, s^B_2\})= \hat P (\omega)(\{s^A_1, s^A_2\}\times \{s^B_1, s^B_2\}) >0$ for all  $\omega \in \Omega,$\smallskip 
\item[(ii)] $ P(\omega)(s^A_i,s^B_j) = \hat P(\omega)(s^A_i,s^B_j)$ for all  $(s^A_i,s^B_j)\in \left(S^A\times S^B\right) \setminus \left(\{s^A_1, s^A_2\}\times \{s^B_1, s^B_2\}\right)$  and all  $\omega \in \Omega,$ \smallskip
\item[(iii)] $\hat P\vert_{\{s^A_1, s^A_2\}\times \{s^B_1, s^B_2\}}$  strictly Blackwell dominates  $P\vert_{\{s^A_1, s^A_2\}\times \{s^B_1, s^B_2\}},$\smallskip
\end{itemize}
then $\hat P$ strictly Blackwell dominates $P$. 
\end{corollary}

This result says that a strict Blackwell improvement of a given distribution $P$ can be found if we focus on two different elements of $S^A$ and two different elements of $S^B$, and apply the binary results established earlier in the paper to the conditional joint distributions of the four corresponding joint signal realizations, leaving the conditional distributions of all other signal realizations unchanged.\medskip

\begin{table}[h]
    \begin{center}
    \setcellgapes{3pt}
    \makegapedcells
\begin{tabular}{c | *{3}{>{$}w{c}{6em}<{$} |}}
\mcc{}  & \mcc{$s^B_1$}     & \mcc{$s^B_2$}     & \mcc{$s^B_3$}     \\
    \cline{2-4}
$s^A_1$       & 0.18  & 0.12 & 0.1 \\
    \cline{2-4}
$s^A_2$       & 0.12  & 0.08  & 0.1 \\
    \cline{2-4}
$s^A_3$       & 0.1  & 0.1 & 0.1  \\
    \cline{2-4}
\mcc{}  & \mcc[3]{$\omega_g$}
\end{tabular}
    \hskip 15mm
\begin{tabular}{c | *{3}{>{$}w{c}{6em}<{$} |}}
\mcc{}  & \mcc{$s^B_1$}     & \mcc{$s^B_2$}     & \mcc{$s^B_3$}     \\
    \cline{2-4}
$s^A_1$       & 0.048 & 0.072  & 0.2 \\
    \cline{2-4}
$s^A_2$       &  0.072  & 0.108 & 0.1 \\
    \cline{2-4}
$s^A_3$       &  0.1  & 0.1  & 0.2 \\
    \cline{2-4}
\mcc{}  & \mcc[3]{$\omega_b$}
\end{tabular}
    \end{center}
\captionof{table}{The initial $3\times3$ joint distribution $P$.}
\label{P_3x3}
\end{table}

Below we illustrate how to get a Blackwell improvement from $P$ to $\hat{P}$ using Corollary~\ref{2x2Impovement}. The distribution of $P$ is shown in Table~\ref{P_3x3}. Note that $P(\omega_g)(\{s^A_1, s^A_2\}\times \{s^B_1, s^B_2\})=0.5$ and $P(\omega_b)(\{s^A_1, s^A_2\}\times \{s^B_1, s^B_2\})=0.3$. So the distribution of $P\vert_{\{s^A_1, s^A_2\}\times \{s^B_1, s^B_2\}}$ is shown in Table~\ref{independent_conditional}. For example, 

\[
P\vert_{\{s^A_1, s^A_2\}\times \{s^B_1, s^B_2\}}\left(\omega_g\right)\left(s^A_1, s^B_1\right)=P\left(\omega_g\right)\left(s^A_1, s^B_1\right)/0.5.
\] Its marginal distributions correspond to $\alpha_g=\alpha_b=\beta_g=\beta_b=0.6$ and $P\vert_{\{s^A_1, s^A_2\}\times \{s^B_1, s^B_2\}}$ is the conditionally independent joint distribution. The Blackwell worst joint distribution for these marginal distributions is the perfectly correlated one (with $d_g=d_b=0$), denoted by $\tilde{P}\vert_{\{s^A_1, s^A_2\}\times \{s^B_1, s^B_2\}}$, whose distribution is shown in Table~\ref{worst_conditional}. Let 

\[
\hat{P}\vert_{\{s^A_1, s^A_2\}\times \{s^B_1, s^B_2\}} \equiv \frac{5}{3}P\vert_{\{s^A_1, s^A_2\}\times \{s^B_1, s^B_2\}}-\frac{2}{3}\tilde{P}\vert_{\{s^A_1, s^A_2\}\times \{s^B_1, s^B_2\}}.
\] Then the distribution of $\hat{P}\vert_{\{s^A_1, s^A_2\}\times \{s^B_1, s^B_2\}}$ is shown in Table~\ref{northeast_conditional} and $\hat{P}\vert_{\{s^A_1, s^A_2\}\times \{s^B_1, s^B_2\}}$ strictly Blackwell dominates $P\vert_{\{s^A_1, s^A_2\}\times \{s^B_1, s^B_2\}}$ according to Proposition~\ref{MovingAway}. To satisfy the condition in Corollary~\ref{2x2Impovement}, we need $\hat{P}(\omega_g)(\{s^A_1, s^A_2\}\times \{s^B_1, s^B_2\})=0.5$ and $\hat{P}(\omega_b)(\{s^A_1, s^A_2\}\times \{s^B_1, s^B_2\})=0.3$. So the distribution of $\hat{P}$ is shown in Table~\ref{Phat_3x3}. For example, 

\[
\hat{P}\left(\omega_g\right)\left(s^A_1, s^B_1\right)=\hat{P}\vert_{\{s^A_1, s^A_2\}\times \{s^B_1, s^B_2\}}\left(\omega_g\right)\left(s^A_1, s^B_1\right)\times 0.5.
\]

\begin{table}[h]
    \begin{center}
    \setcellgapes{3pt}
    \makegapedcells
\begin{tabular}{c | *{2}{>{$}w{c}{6em}<{$} |}}
\mcc{}  & \mcc{$s^B_1$}     & \mcc{$s^B_2$}     \\
    \cline{2-3}
$s^A_1$       & 0.36  & 0.24 \\
    \cline{2-3}
$s^A_2$       & 0.24   & 0.16  \\
    \cline{2-3}
\mcc{}  & \mcc[2]{$\omega_g$}
\end{tabular}
    \hskip 15mm
\begin{tabular}{c | *{2}{>{$}w{c}{6em}<{$} |}}
\mcc{}  & \mcc{$s^B_1$}     & \mcc{$s^B_2$}     \\
    \cline{2-3}
$s^A_1$       & 0.16 & 0.24  \\
    \cline{2-3}
$s^A_2$       &  0.24  & 0.36   \\
    \cline{2-3}
\mcc{}  & \mcc[2]{$\omega_b$}
\end{tabular}
    \end{center}
\captionof{table}{The conditional joint distribution of $P$ on the selected
$2\times2$ block.}
\label{independent_conditional}
\end{table}

\begin{table}[h]
    \begin{center}
    \setcellgapes{3pt}
    \makegapedcells
\begin{tabular}{c | *{2}{>{$}w{c}{6em}<{$} |}}
\mcc{}  & \mcc{$s^B_1$}     & \mcc{$s^B_2$}     \\
    \cline{2-3}
$s^A_1$       & 0.6  & 0 \\
    \cline{2-3}
$s^A_2$       & 0   & 0.4  \\
    \cline{2-3}
\mcc{}  & \mcc[2]{$\omega_g$}
\end{tabular}
    \hskip 15mm
\begin{tabular}{c | *{2}{>{$}w{c}{6em}<{$} |}}
\mcc{}  & \mcc{$s^B_1$}     & \mcc{$s^B_2$}     \\
    \cline{2-3}
$s^A_1$       & 0.4 & 0  \\
    \cline{2-3}
$s^A_2$       &  0  & 0.6   \\
    \cline{2-3}
\mcc{}  & \mcc[2]{$\omega_b$}
\end{tabular}
    \end{center}
\captionof{table}{The Blackwell worst joint distribution for the marginal distributions
of the selected $2\times2$ block.}
\label{worst_conditional}
\end{table}

\begin{table}[h]
    \begin{center}
    \setcellgapes{3pt}
    \makegapedcells
\begin{tabular}{c | *{2}{>{$}w{c}{6em}<{$} |}}
\mcc{}  & \mcc{$s^B_1$}     & \mcc{$s^B_2$}     \\
    \cline{2-3}
$s^A_1$       & 0.2  & 0.4 \\
    \cline{2-3}
$s^A_2$       & 0.4   & 0  \\
    \cline{2-3}
\mcc{}  & \mcc[2]{$\omega_g$}
\end{tabular}
    \hskip 15mm
\begin{tabular}{c | *{2}{>{$}w{c}{6em}<{$} |}}
\mcc{}  & \mcc{$s^B_1$}     & \mcc{$s^B_2$}     \\
    \cline{2-3}
$s^A_1$       & 0 & 0.4  \\
    \cline{2-3}
$s^A_2$       &  0.4  & 0.2   \\
    \cline{2-3}
\mcc{}  & \mcc[2]{$\omega_b$}
\end{tabular}
    \end{center}
\captionof{table}{A strict Blackwell improvement of the conditional joint distribution of $P$.}
\label{northeast_conditional}
\end{table}

\begin{table}[h]
    \begin{center}
    \setcellgapes{3pt}
    \makegapedcells
\begin{tabular}{c | *{3}{>{$}w{c}{6em}<{$} |}}
\mcc{}  & \mcc{$s^B_1$}     & \mcc{$s^B_2$}     & \mcc{$s^B_3$}     \\
    \cline{2-4}
$s^A_1$       & 0.1  & 0.2 & 0.1 \\
    \cline{2-4}
$s^A_2$       & 0.2  & 0  & 0.1 \\
    \cline{2-4}
$s^A_3$       & 0.1  & 0.1 & 0.1  \\
    \cline{2-4}
\mcc{}  & \mcc[3]{$\omega_g$}
\end{tabular}
    \hskip 15mm
\begin{tabular}{c | *{3}{>{$}w{c}{6em}<{$} |}}
\mcc{}  & \mcc{$s^B_1$}     & \mcc{$s^B_2$}     & \mcc{$s^B_3$}     \\
    \cline{2-4}
$s^A_1$       & 0 & 0.12  & 0.2 \\
    \cline{2-4}
$s^A_2$       &  0.12  & 0.06 & 0.1 \\
    \cline{2-4}
$s^A_3$       &  0.1  & 0.1  & 0.2 \\
    \cline{2-4}
\mcc{}  & \mcc[3]{$\omega_b$}
\end{tabular}
    \end{center}
\captionof{table}{The $3\times3$ joint distribution $\hat{P}$
after the Blackwell improvement.}
\label{Phat_3x3}
\end{table}

Building on Corollary~\ref{2x2Impovement}, and using the results of Sections \ref{BlackwellWorst} and  \ref{BlackwellImprovements}, we obtain the following result that is an extension of Corollary \ref{EverythingDominated}\footnote{Corollary \ref{EverythingDominated} relies on \eqref{PosteriorNormalization2} (indicating both marginal distributions are informative), which may not hold in this context. We proved that Corollary \ref{EverythingDominated} is still true when one or both marginal distributions are uninformative in Appendix~\ref{uninformative}.}.

\begin{corollary}
Every signal $P\in \mathcal{D}$ for which there are $s^A_1,s^A_2\in S^A$ with $s^A_1\neq s^A_2$ and $s^B_1,s^B_2\in S^B$ with $s^B_1\neq s^B_2$ such that 
\[P(\omega)(s^A_i,s^B_j)>0 \mbox{ for all } i,j\in \{1,2\} \mbox{ and all }\omega \in \Omega\]
is strictly Blackwell dominated.
\label{GeneralizedEverythingDominated}
\end{corollary}

This result shows that all joint distributions that are not strictly Blackwell dominated must be characterized by ``sparse'' Markov matrices, that is, Markov matrices for which many joint signal realizations have zero probability conditional on at least one of the two states.

\vskip 1cm 

\section{Conclusion}
\label{conclusion}

Several questions remain open. First, within the two-state, two-realization setting, a complete characterization of strictly Blackwell undominated joint distributions for general asymmetric parameter values is still missing: Proposition~\ref{symmetric} gives a complete characterization in the symmetric case, while Propositions~\ref{high_info} and~\ref{twocorners} provide partial characterizations for asymmetric cases. Second, Proposition~\ref{fullrank_unique} extends the uniqueness of the Blackwell worst distribution to finite states and finite signal realizations and Proposition~\ref{extreme_posterior} extends the analysis to binary states with finite signal realizations, but a complete treatment of general finite state and signal spaces, and an extension to more than two experts, remain for future work; the general results in Appendix~\ref{general} may provide useful tools for such extensions. Third, we have assumed that experts report their information truthfully. If experts cannot be trusted to report truthfully, new incentive issues arise that are an important additional avenue for investigation. For example, while perfectly correlated signals are not valuable in our setting, they may help monitor truth telling when incentive issues are important.\vskip 1cm 

\bibliographystyle{econ}
\bibliography{Diverse}

\newpage
 
\begin{appendix}

\section{Strict Blackwell Dominance: General Results}
\label{general}

The results in this appendix are stated for general signal distributions, not only for the joint distributions with fixed marginal distributions studied in the main text. They are collected here because several proofs in the main text rely on them, but their validity is broader. \medskip

Suppose that there is a finite set of states of the world $\Omega$ with uniform prior distribution. We fix a finite set $S$ of possible signal realizations. A signal $P$ is a mapping: 
\[P: \Omega \rightarrow \Delta(S)\]
where $\Delta(S)$ is the set of all probability distributions over $S$. $P$ can be identified with a Markov matrix where rows correspond to states, columns correspond to signal realizations, and each entry describes the probability of a signal realization conditional on a state. Let $\mathcal{P}$ be the set of all such matrices. The set $\mathcal{P}$ is obviously convex.\medskip

A ``finite decision problem'' is a pair $(A,u)$ where $A$ is a finite set (the set of actions), and $u$ is a utility function of the form $u:A\times \Omega \rightarrow \mathds{R}$. We write $V\left(\left(A,u\right),P\right)$ for the ex ante expected utility that the decision maker obtains when first observing the realization $s$ of signal $P$ and then choosing the action that maximizes expected utility conditional on $s$. A signal $P$ Blackwell dominates a signal $P'$ if $V\left(\left(A,u\right),P\right) \geq V\left(\left(A,u\right),P'\right)$ for all finite decision problems $(A,u)$ \citep{Blackwell1951}. Thus, $P$ strictly Blackwell dominates $P'$ if $V\left(\left(A,u\right),P\right) \geq V\left(\left(A,u\right),P'\right)$ for all finite decision problems $(A,u)$, with strict inequality for at least one finite decision problem $(A,u)$.\medskip 

We shall be interested in the lower and upper contour sets in the strict Blackwell order of given signals $P$. A key observation that helps to derive properties of these sets is that for fixed finite decision problem $(A,u)$ the value function  $V\left(\left(A,u\right),P\right)$ is convex in $P$:

\begin{proposition}
For all finite decision problems $(A,u)$, all $P,P'\in \mathcal{P}$,  and all $\lambda \in [0,1]$: 
\[V\left(\left(A,u\right),\lambda P + (1-\lambda) P'\right) \leq \lambda V\left(\left(A,u\right),P\right) + (1-\lambda) V\left(\left(A,u\right),P'\right).\]
\label{ConvexValue}
\end{proposition}

\begin{proof}
$V\left(\left(A,u\right),\lambda P + (1-\lambda) P'\right)$ is the expected utility that the decision maker obtains when choosing conditionally optimal actions in $(A,u)$ after observing the signal that follows distribution $P$ with probability $\lambda$ and distribution $P'$ with probability $(1-\lambda)$, and if the decision maker is \emph{not} told whether the signal was generated by $P$ or by $P'$. By contrast, $\lambda V\left(\left(A,u\right),P\right) + (1-\lambda) V\left(\left(A,u\right),P'\right)$ is the expected utility in the same situation if the decision maker \emph{is} told whether the signal was generated by $P$ or $P'$. Because the value of information for a decision maker  is always non-negative, the latter expression is at least as large as the former expression. 
\end{proof}\bigskip

The lower contour sets of a convex function are convex. The lower contour sets of the strict Blackwell dominance relation are therefore intersections of convex sets, and thus themselves convex. A precise statement of this observation is as follows. 

\begin{lemma}
If $P\in \mathcal{P}$ strictly Blackwell dominates both $P'\in \mathcal{P}$ and $P^*\in \mathcal{P}$ and if $\lambda \in (0,1)$, then $P$ strictly Blackwell dominates $\lambda P' +(1-\lambda)P^*$.
\label{convex1}
\end{lemma}

\begin{proof}
The convexity of $V$ immediately implies that $P$  Blackwell dominates $\lambda P' +(1-\lambda)P^*$. It remains to show that there exists a finite decision problem $(A,u)$ such that: 
\[V\left(\left(A,u\right),P\right) > V\left(\left(A,u\right),\lambda P' +(1-\lambda)P^*\right).\]
Because $P$ strictly Blackwell dominates $P'$ we can find a decision problem $(A,u)$ such that $V\left(\left(A,u\right),P\right) >V\left(\left(A,u\right),P'\right).$  For this decision problem we have: 
\[V\left(\left(A,u\right),P\right) > \lambda V\left(\left(A,u\right),P'\right)+ (1-\lambda) V\left(\left(A,u\right),P^*\right) \geq  V\left(\left(A,u\right),\lambda P' +(1-\lambda)P^*\right),\]
The first inequality follows from the choice of $(A,u)$ and the fact that $P$ Blackwell dominates $P^*$, and the second inequality follows from the fact that $V$ is convex. This sequence of two inequalities implies what we had to show.
\end{proof}
\bigskip

A slightly different, but closely related result about lower contour sets is the following. We omit the proof. 

\begin{lemma}
Let $P,P'\in \mathcal{P}$ and suppose $P$ strictly Blackwell dominates $P'$. Then for all $\lambda \in \left[0,1\right)$, $P$ strictly Blackwell dominates $\lambda P+\left(1-\lambda\right)P'$.
\label{convex2}
\end{lemma}

The upper contour sets of convex functions are the complements of convex sets. The upper contour sets of the strict Blackwell order are intersections of such sets. The following lemma states a property of the complements of convex sets that is preserved under intersection.  If signal $P'$ is in the lower contour set of a signal $P$ then the line segment pointing from $P$ into the opposite direction of $P'$ is  in the upper contour set of $P$. 

\begin{lemma}
Let $P, P'\in \mathcal{P}$ and suppose $P$ strictly Blackwell dominates $P'$. If $\lambda>0$ and $P+\lambda (P-P')\in \mathcal{P}$ then $P+\lambda (P-P')$ strictly Blackwell dominates $P$.
\label{PointingAway}
\end{lemma}

\begin{proof}
 Define $P^*\equiv P+\lambda (P-P')$.  Note that:
 \[P=\frac{\lambda}{1+\lambda}P'+\frac{1}{1+\lambda}P^*.\]
 Because $V$ is convex, for every finite decision problem $(A,u)$:
\[V\left(\left(A,u\right),P\right) \leq \frac{\lambda}{1+\lambda} V\left(\left(A,u\right),P'\right) +\frac{1}{1+\lambda} V\left(\left(A,u\right),P^*\right) .\]
 Because $P$ Blackwell dominates $P'$, this implies: 
\[V\left(\left(A,u\right),P\right) \leq \frac{\lambda}{1+\lambda} V\left(\left(A,u\right),P\right) +\frac{1}{1+\lambda} V\left(\left(A,u\right),P^*\right).\]
This is equivalent to: 
\[V\left(\left(A,u\right),P\right) \leq  V\left(\left(A,u\right),P^*\right).\]
Therefore, $P^*$ Blackwell dominates $P$. It is easy to see that the strict Blackwell dominance of $P$ over $P'$ implies that there exists a finite decision problem in which the last inequality is strict, and thus $P^*$ strictly Blackwell dominates $P$.
 \end{proof}\bigskip

A special case of Lemma \ref{PointingAway} arises when there is a subset $\widehat {\mathcal{P}}$ of  $\mathcal{P}$ such that one distribution in $\widehat {\mathcal{P}}$ is strictly Blackwell dominated by \emph{all} other distributions in $\widehat {\mathcal{P}}$. In this case \emph{every} distribution in the interior of $\widehat {\mathcal{P}}$  can be strictly Blackwell improved upon by moving away from the ``Blackwell worst'' distribution on a straight line that points into the opposite direction of the worst distribution while staying within $\widehat {\mathcal{P}}$.\footnote{If the distribution itself is the ``Blackwell worst'' one, any movement away from it is obviously a Blackwell improvement.} This is the case with which Proposition \ref{MovingAway} below deals.\medskip 

We can extend Lemma \ref{PointingAway} slightly to obtain the following monotonicity result. 

\begin{lemma}
Let $P, P'\in \mathcal{P}$ and suppose $P$ strictly Blackwell dominates $P'$. If $\lambda> \lambda'>0$ and $P+\lambda (P-P')\in \mathcal{P}$, then $P+\lambda (P-P')$ strictly Blackwell dominates $P+\lambda' (P-P')$.
\label{MovingFurtherAway}
\end{lemma}

\begin{proof}
Define $P^* \equiv P+\lambda (P-P')$ and $P^\circ \equiv P+\lambda' (P-P')$. By Lemma \ref{PointingAway} $P^\circ $ strictly Blackwell dominates $P$. Moreover: 
\[P^*= P^\circ+\frac{\lambda-\lambda'}{\lambda'}(P^\circ-P).\]
Therefore, applying Lemma \ref{PointingAway} again, $P^*$ strictly Blackwell dominates $P^\circ$. 
\end{proof}\bigskip

Next, we shall show a simple decomposability property of Blackwell dominance. This is relevant in the context of our paper because we focus on signals with a small number of realizations. Decomposability of Blackwell dominance means that results about Blackwell dominance when there is a small number of signal realizations imply results about Blackwell dominance when there is a large number of signal realizations.\medskip 

Let $P\in \mathcal{P}$. For any $\hat S\subseteq S$ and $\omega \in \Omega$ we denote by $P(\omega)(\hat S)$ the probability that $P$ assigns  in state $\omega$ to signal realizations in $\hat S$. 
If $P(\omega)(\hat S)>0$ for all $\omega \in \Omega$ then we denote by $P\vert_{\hat S}$ the signal that has realizations in $\hat S$ and where for each $\omega \in \Omega$ the distribution $P\vert_{\hat S}(\omega)$ is the conditional distribution of $P(\omega)$ on $\hat S$.

\begin{proposition}
Suppose $P,\hat P\in \mathcal{P}$, and  let $\left\{S_1, \cdots, S_n\right\}$ be a partition of $S$. If for all $ i \in \left\{1, \cdots, n\right\}$:
\[
P(\omega)(S_i)= \hat P (\omega)(S_i)>0  \mbox{ for all } \omega \in \Omega, 
\] 
and if for all $i\in \left\{ 1, \cdots, n\right\}$: 
\[
\hat P\vert_{S_i} \mbox{ Blackwell dominates } P\vert_{S_i}, 
\] 
then $\hat P$ Blackwell dominates $P$. If, in addition, there exists an $i \in \left\{1, \cdots, n\right\}$ such that  $\hat P\vert_{S_i}$ strictly Blackwell dominates $P\vert_{S_i}$, then $\hat P$ strictly Blackwell dominates $P$.
\label{decomposition}
\end{proposition}

\begin{proof}
We denote by $P(S_i)$ the prior probability that the signal $P$ has a realization in the set $S_i$. We define $\hat P(S_i)$ analogously. Note that the proposition's assumptions imply: 
\[P(S_i)=\hat P(S_i) \quad \mbox{ for all } i=1,2,\ldots,n.\]
\medskip

For arbitrary finite decision problem $(A,u)$ we write $V_{S_i}((A,u),P\vert_{S_i})$ for the expected utility that the decision maker obtains choosing optimally when the prior distribution of the state $\omega$ is the conditional distribution of $\omega$ conditional on the realization of $P$ being contained in $S_i$, and when the decision maker observes signal $P\vert_{S_i}$. Observe that $V(...)$ denotes the value function when the prior distribution is the uniform distribution, whereas  $V_{S_i}(...)$ denotes the value function for a modified prior. Now we note that the proposition's assumptions imply: 
\[V_{S_i}((A,u),\hat P\vert_{S_i}) \geq V_{S_i}((A,u), P\vert_{S_i})  \quad \mbox{ for all } i=1,2,\ldots,n.\]
This is true because the assumptions of the proposition imply that for every $i$ the conditional distribution of the state conditional on the signal realization being in $S_i$ is the same for $P$ and $\hat P$. Moreover, for every $i$, $\hat P\vert_{S_i}$ Blackwell dominates $P\vert_{S_i}$, and Blackwell dominance is independent of the prior distribution of the state.\medskip 

We conclude the proof of the first claim in the proposition by noting that for every finite decision problem $(A,u)$ we have:
\[V\left(\left(A,u\right),P\right)=\sum_{i=1}^n P(S_i) V_{S_i}\left(\left(A,u\right),P\vert_{S_i}\right),\]
and 
\[V\left(\left(A,u\right),\hat P\right)=\sum_{i=1}^n \hat P(S_i) V_{S_i}\left(\left(A,u\right),\hat P\vert_{S_i}\right).\]
Because for every $i$ the term in the sum in the bottom equation is at least as large as the corresponding term in the sum in the top equation, we conclude that $\hat P$ Blackwell dominates $P$.\medskip

To prove the second claim in the proposition, it is sufficient to show that there are $(A,u)$ and $i\in \{1,2,\ldots,n\}$ such that: 
\[V_{S_i}((A,u),\hat P\vert_{S_i}) > V_{S_i}((A,u), P\vert_{S_i}).\]
This follows from the assumption that $\hat P\vert_{S_i}$ strictly Blackwell dominates $P\vert_{S_i}$, and from the fact that strict Blackwell dominance, like Blackwell dominance, is independent of the prior.

\end{proof}

\vskip 1cm

\section{Proofs for Section \ref{BlackwellWorst}}\bigskip

\subsection{Proof that \eqref{incomparable_order} implies $\alpha_g<\beta_g$ and $\alpha_b>\beta_b$}
\label{algebra}\

\bigskip

We repeat \eqref{incomparable_order}: 
\[
\frac{1-\beta_g}{1-\beta_g+\beta_b}<\frac{1-\alpha_g}{1-\alpha_g+\alpha_b}\quad  \mbox{ and } \quad \frac{\beta_g}{\beta_g+1-\beta_b}<\frac{\alpha_g}{\alpha_g+1-\alpha_b}.
\]
This is equivalent to:
\[\beta_b>\frac{\alpha_b(1-\beta_g)}{1-\alpha_g} \quad \mbox{ and } \quad 1-\beta_b > \frac{\beta_g(1-\alpha_b)}{\alpha_g}.\]
Adding up these two inequalities, and re-arranging, yields: 
\[(\alpha_g-\beta_g)(1-\alpha_g-\alpha_b)>0.\]
Now recall that by assumption $\alpha_g+\alpha_b>1$. Therefore, we obtain: $\alpha_g<\beta_g.$ But then it follows immediately from the second inequality in \eqref{incomparable_order} that we must have: $\alpha_b>\beta_b$.\bigskip

\section{Proofs for Section \ref{BlackwellImprovements}}
\bigskip

\subsection{Proof of Proposition \ref{Disagreement}}
\label{disagreement_proof}\

\bigskip

When
\[
(\alpha_g,\alpha_b,\beta_g,\beta_b)\in [0.5-\varepsilon, 0.5+\varepsilon]^4
\]
then the lowest posterior probabilities of $\omega_g$ that the decision maker may have after observing the realizations of conditionally independent signals is: 
\[\frac{(0.5-\varepsilon)^2}{(0.5-\varepsilon)^2+(0.5+\varepsilon)^2}.\]
A simple lower bound for this probability can be found as follows:
\[
\frac{(0.5-\varepsilon)^2}{(0.5-\varepsilon)^2+(0.5+\varepsilon)^2} =\frac{0.25+\varepsilon^2-\varepsilon}{0.5 +2\varepsilon^2} =0.5 - \frac{\varepsilon}{0.5+2\varepsilon^2} \geq 0.5-2\varepsilon\\
\]
A symmetric calculation applies to the largest posterior probabilities of $\omega_g$ that the decision maker may have after observing the realizations of conditionally independent signals, and thus we may conclude that the posterior probabilities of $\omega_g$ that have positive probabilities when signals are conditionally independent are contained in the interval: 
\[[0.5-2\varepsilon, 0.5+2\varepsilon].\]
\medskip

 Proposition 5 in \cite{Borgers2024} implies that $(d_g,d_b)$ Blackwell dominates conditionally independent signals if  the following four inequalities hold:
\begin{eqnarray*}
\frac{\alpha_g-d_g}{\alpha_g - d_g+(1-\beta_b)-d_b} < 0.5-2\varepsilon, &&\frac{(1-\beta_g)-d_g}{(1-\beta_g)-d_g+\alpha_b-d_b} < 0.5 - 2\varepsilon, \\
\frac{d_g}{d_g+(\beta_b-\alpha_b)+d_b} > 0.5+2\varepsilon, &&  \frac{(\beta_g-\alpha_g)+d_g}{(\beta_g-\alpha_g)+d_g+ d_b}>0.5+2\varepsilon.
\end{eqnarray*}
The left hand sides of these four inequalities are the four posterior probabilities that can arise under any joint distribution of $s^A$ and $s^B$.\medskip 

Consider the first two inequalities. We begin by deriving an upper bound for $(\alpha_g-d_g)$ and $(1-\beta_g-d_g)$. For $\alpha_g-d_g$ such an upper bound can be obtained as follows:
\[\alpha_g-d_g \leq \alpha_g - \left(\min\{\alpha_g,1-\beta_g\} -\delta\right)= \max \{0, 1-\alpha_g-\beta_g\}+\delta\leq 2\varepsilon+\delta.\] 
A symmetric argument obtains an identical upper bound for $(1-\beta_g-d_g)$. We conclude that our two inequalities are implied by:
\[
\frac{2\varepsilon+\delta}{2\varepsilon + \delta + (1-\beta_b)-d_b} < 0.5-2\varepsilon \quad \mbox{ and } \quad \frac{2\varepsilon+\delta}{2 \varepsilon + \delta + \alpha_b-d_b} < 0.5 - 2\varepsilon.
\]
Next, we derive a lower bound for $(\alpha_b-d_b)$ and $(1-\beta_b-d_b)$. For $(\alpha_b-d_b)$ such a lower bound can be obtained as follows:
\[  
\alpha_b-d_b\geq \alpha_b-(\max\{0,\alpha_b-\beta_b)\}+\delta)=\min\{\alpha_b, \beta_b\}-\delta\geq 0.5-\varepsilon-\delta.
\]
A symmetric argument obtains an identical lower bound for $(1-\beta_b-d_b)$.  We conclude that our two inequalities are implied by:
\begin{eqnarray*}
\frac{2\varepsilon+\delta}{2\varepsilon + \delta + 0.5-\varepsilon-\delta} &<& 0.5-2\varepsilon \Leftrightarrow\\
\frac{2\varepsilon+\delta}{0.5+\varepsilon} &<& 0.5-2\varepsilon \Leftrightarrow\\
\delta&<&0.25-2.5\varepsilon-2\varepsilon^2
\end{eqnarray*}
\medskip

We next turn to the third and fourth inequalities that imply Blackwell dominance. We begin by deriving lower bounds for $d_g$ and $(\alpha_g-\beta_g+d_g)$. For $d_g$ such a lower bound can be obtained as follows:
\[
d_g\geq \min\{\alpha_g,1-\beta_g\}-\delta \geq 0.5-\varepsilon-\delta.
\] 
A symmetric calculation shows that the same lower bound also holds for $(\alpha_g-\beta_g+d_g)$. We can therefore conclude that our two inequalities are implied by:
\[
\frac{ 0.5-\varepsilon-\delta}{ 0.5-\varepsilon-\delta+(\beta_b-\alpha_b)+d_b} > 0.5+2\varepsilon \quad \mbox{ and } \quad  \frac{ 0.5-\varepsilon-\delta}{ 0.5-\varepsilon-\delta + d_b}>0.5+2\varepsilon.
\]
Next, we obtain upper bounds for $d_b$ and $(\beta_b-\alpha_b+d_b)$. For $d_b$ such an upper bound can be obtained as follows:
\[
d_b\leq \max\{0,\alpha_b-\beta_b\}+\delta \leq 2\varepsilon+\delta.
\]
A symmetric calculation shows that the same upper bound also holds for $(\beta_b-\alpha_b+d_b)$. We conclude that our two inequalities are implied by:
\begin{eqnarray}
\frac{ 0.5-\varepsilon-\delta}{ 0.5-\varepsilon-\delta+2\varepsilon+\delta} &>& 0.5+2\varepsilon  \Leftrightarrow \nonumber \\
\frac{ 0.5-\varepsilon-\delta}{ 0.5+\varepsilon} &>& 0.5+2\varepsilon  \Leftrightarrow\nonumber \\
\delta&<&0.25-2.5\varepsilon-2\varepsilon^2,\label{delta}
\end{eqnarray}
which is the same inequality as we obtained before.\medskip

We can now choose $\bar \varepsilon$ so that $\varepsilon < \bar \varepsilon$ implies that the right hand side of \eqref{delta} is strictly positive, and then, for given $\varepsilon < \bar \varepsilon$, choose $\bar \delta$ to be the minimum of the right hand side of \eqref{delta}, $\bar d_g-\underline d_g$ and $\bar d_b-\underline d_b$.

\section{Proofs for Section \ref{BlackwellUndominated}}\bigskip

\subsection{Proof of Proposition~\ref{symmetric}}\
\label{SymmetricProof}\bigskip

With $\alpha_g=\alpha_b=\beta_g=\beta_b=\gamma$, the Blackwell worst joint signal distribution corresponds to $d_g=0$ and $d_b=0$. Denote the joint signal distributions with $d_g=\bar{d}_g$ or $d_b=\bar{d}_b$ by $\mathcal{S}$. Then Proposition~\ref{MovingAway} indicates that only the joint signal distributions in $\mathcal{S}$ may be strictly Blackwell undominated. Also, a joint signal distribution is strictly Blackwell undominated if it is not strictly Blackwell dominated by any joint signal distribution in $\mathcal{S}$.

(1) We will prove that there are no distributions of posteriors implied by joint signal distributions in $\mathcal{S}$ that are strict mean preserving spreads of the distributions of posteriors implied by the joint signal distributions corresponding to $d_g=0$ and $d_b=\bar{d}$.

In the posterior distribution implied by the joint signal distributions corresponding to $d_g=0$ and $d_b=\bar{d}$ the probability of the posterior probability of $\omega_g$ being $1$ (observing $s_g^A s_g^B$) equals $\frac{\gamma}{2}$ and the probability of the posterior probability of $\omega_g$ being $0$ (observing $s_g^A s_b^B$ or $s_b^A s_g^B$) equals $1-\gamma$. To be a mean preserving spread of this distribution, the probability of the posterior probability of $\omega_g$ being $1$ must be at least $\frac{\gamma}{2}$ and the probability of the posterior probability of $\omega_g$ being $0$ must be at least $1-\gamma$. When $d_g\in \left(0, \bar{d}\right]$ and $d_b=\bar{d}$, the posterior probability of $\omega_g$ being $1$ (observing $s_g^A s_g^B$) equals $\frac{\gamma-d_g}{2}<\frac{\gamma}{2}$. When $d_g=\bar{d}$ and $d_b \in \left(0, \bar{d}\right)$, the posterior probability of $\omega_g$ being $1$ equals $0<\frac{\gamma}{2}$. When $d_g=\bar{d}$ and $d_b=0$, the probability of the posterior probability of $\omega_g$ being $1$ (observing $s_g^A s_b^B$ or $s_b^A s_g^B$) equals $1-\gamma$ and the probability of the posterior probability of $\omega_g$ being $0$ (observing $s_b^A s_b^B$) equals $\frac{\gamma}{2}$. So if $\gamma \in \left(\frac{1}{2}, \frac{2}{3}\right) \cup \left(\frac{2}{3}, 1\right)$, either $1-\gamma<\frac{\gamma}{2}$ or $\frac{\gamma}{2}<1-\gamma$. If $\gamma=\frac{2}{3}$, $\left(0,\bar{d}\right)$ and $\left(\bar{d},0\right)$ lead to the same distribution over posteriors. In summary, there are no distributions of posteriors implied by joint signal distributions in $\mathcal{S}$ that are strict mean preserving spreads of the distributions of posteriors implied by $\left(0,\bar{d}\right)$.

(2) The proof that there are no distributions of posteriors implied by joint signal distributions in $\mathcal{S}$ that are strict mean preserving spreads of the distributions of posteriors implied by the joint signal distributions corresponding to $d_g=\bar{d}$ and $d_b=0$. is similar to (1).

(3) We will prove that, for $\gamma \in \left(\frac{1}{2}, \frac{3}{4}\right]$, the joint signal distributions corresponding to $d_g \in \left(0,\bar{d}\right]$ and $d_b=\bar{d}$ are strictly Blackwell dominated by the joint signal distributions corresponding to $d_g=0$ and $d_b=\bar{d}$, and the joint signal distributions corresponding to $d_g=\bar{d}$ and $d_b
\in \left(0,\bar{d}\right]$ are strictly Blackwell dominated by the joint signal distributions corresponding to $d_g=\bar{d}$ and $d_b=0$. 

First consider joint signal distributions with $d_g \in \left(0,\bar{d}\right]$ and $d_b=\bar{d}$. In the implied posterior distribution, the probability of the posterior probability of $\omega_g$ being $1$ (observing $s_g^A s_g^B$) equals $\frac{\gamma-d_g}{2}$, the probability of the posterior probability of $\omega_g$ being $\frac{d_g}{d_g+1-\gamma}$ (observing $s_g^A s_b^B$ or $s_b^A s_g^B$) equals $d_g+1-\gamma$, and the probability of the posterior probability of $\omega_g$ being $\frac{1-\gamma-d_g}{\gamma-d_g}$ (observing $s_b^A s_b^B$) equals $\frac{\gamma-d_g}{2}$.

Note in the posterior distribution implied by the joint signal distributions corresponding to $d_g=0$ and $d_b=\bar{d}$, the probability of the posterior probability of $\omega_g$ being $1$ (observing $s_g^A s_g^B$) equals $\frac{\gamma}{2}$, the probability of the posterior probability of $\omega_g$ being $0$ (observing $s_g^A s_b^B$ or $s_b^A s_g^B$) equals $1-\gamma$, and the probability of the posterior probability of $\omega_g$ being $\frac{1-\gamma}{\gamma}$ (observing $s_b^A s_b^B$) equals $\frac{\gamma}{2}$.

The posterior distribution implied by the joint signal distributions corresponding to $d_g=0$ and $d_b=\bar{d}$ is a mean preserving spread of the posterior distribution implied by a joint signal distribution with $d_g \in \left(0,\bar{d}\right]$ and $d_b=\bar{d}$, if and only if there exists $\theta_i \in \mathbb{R}_+, i=1, 2, ..., 6$ such that \begin{gather*}
\theta_1+\theta_2+\theta_3=1\\
\theta_4+\theta_5+\theta_6=1\\
\frac{d_g}{d_g+1-\gamma}=\theta_1 \cdot 1+\theta_2 \frac{1-\gamma}{\gamma}+\theta_3 \cdot 0\\
\frac{1-\gamma-d_g}{\gamma-d_g}=\theta_4 \cdot 1+\theta_5 \frac{1-\gamma}{\gamma}+\theta_6 \cdot 0\\
\frac{\gamma}{2}=\frac{\gamma-d_g}{2}+\theta_1 \left(d_g+1-\gamma\right)+\theta_4 \frac{\gamma-d_g}{2}\\
\frac{\gamma}{2}=\theta_2 \left(d_g+1-\gamma\right)+\theta_5 \frac{\gamma-d_g}{2}\\
1-\gamma=\theta_3 \left(d_g+1-\gamma\right)+\theta_6 \frac{\gamma-d_g}{2}
\end{gather*} It is equivalent to
\[
\begin{aligned}
\theta_1 &= \frac{d_g}{d_g+1-\gamma} - \frac{1-\gamma}{\gamma}\,\theta_2,\\[6pt]
\theta_3 &= 1 - \frac{d_g}{d_g+1-\gamma} + \frac{1-2\gamma}{\gamma}\,\theta_2,\\[6pt]
\theta_4 &= -\frac{d_g}{\gamma-d_g} + \frac{2(d_g+1-\gamma)(1-\gamma)}{\gamma(\gamma-d_g)}\,\theta_2,\\[6pt]
\theta_5 &= \frac{\gamma}{\gamma-d_g} - \frac{2(d_g+1-\gamma)}{\gamma-d_g}\,\theta_2,\\[6pt]
\theta_6 &= \frac{2(d_g+1-\gamma)(2\gamma-1)}{\gamma(\gamma-d_g)}\,\theta_2,
\end{aligned}
\] where $\theta_2$ is the free variable. 

$\theta_1 \geq 0$ is equivalent to
\[
\theta_2 \le \frac{d_g\,\gamma}{(d_g+1-\gamma)(1-\gamma)}
\] $\theta_3 \geq 0$ is equivalent to
\[
\theta_2 \le \frac{\gamma(1-\gamma)}{(d_g+1-\gamma)(2\gamma-1)}
\] $\theta_4 \geq 0$ is equivalent to
\[
\theta_2 \ge \frac{d_g\,\gamma}{2(d_g+1-\gamma)(1-\gamma)}
\] $\theta_5 \geq 0$ is equivalent to
\[
\theta_2 \le \frac{\gamma}{2(d_g+1-\gamma)}
\] $\theta_6 \geq 0$ is equivalent to
\[
\theta_2 \geq 0
\] Note that
\[
\frac{d_g\,\gamma}{(d_g+1-\gamma)(1-\gamma)} \geq \frac{d_g\,\gamma}{2(d_g+1-\gamma)(1-\gamma)}
\] and 
\[
\frac{\gamma}{2(d_g+1-\gamma)} \geq \frac{d_g\,\gamma}{2(d_g+1-\gamma)(1-\gamma)}
\] So $\theta_2$ exists if and only if
\[
\frac{d_g\,\gamma}{2(d_g+1-\gamma)(1-\gamma)} \leq \frac{\gamma(1-\gamma)}{(d_g+1-\gamma)(2\gamma-1)}
\] which is equivalent to
\[
d_g \le \frac{2(1-\gamma)^2}{2\gamma-1} \equiv \tilde{d}
\] For $\gamma \in \left(\frac{1}{2}, \frac{3}{4}\right]$, $\tilde{d} \geq \bar{d}$, so the joint signal distributions with $d_g \in \left(0,\bar{d}\right]$ and $d_b=\bar{d}$ are Blackwell dominated by the joint signal distributions corresponding to $d_g=0$ and $d_b=\bar{d}$. In (1), we show that the joint signal distributions corresponding to $d_g=0$ and $d_b=\bar{d}$ is not Blackwell dominated by the joint signal distributions with $d_g \in \left(0,\bar{d}\right]$ and $d_b=\bar{d}$. So the joint signal distributions with $d_g \in \left(0,\bar{d}\right]$ and $d_b=\bar{d}$ is strictly Blackwell dominated by the joint signal distributions corresponding to $d_g=0$ and $d_b=\bar{d}$.

The proof that the joint signal distributions corresponding to $d_g=\bar{d}$ and $d_b
\in \left(0,\bar{d}\right]$ are strictly Blackwell dominated by the joint signal distributions corresponding to $d_g=\bar{d}$ and $d_b=0$ is similar.

(4) We will prove that, for $\gamma \in \left(\frac{3}{4}, 1\right)$, there are no distributions of posteriors implied by joint signal distributions in $\mathcal{S}$ that are mean preserving spreads of the distributions of posteriors implied by joint signal distributions with 
\[
\left\{\left(d_g, d_b\right)\vert \left(d_g-\bar d\right)\left(d_b-\bar d\right)=0, d_g>\tilde{d}, d_b>\tilde{d}\right\}.
\]

First consider any joint signal distributions with $d_g=\check{d}_g \in \left(\tilde{d},\bar{d}\right]$ and $d_b=\bar{d}$. 

(a) The proof in (3) illustrates that it is not strictly Blackwell dominated by the joint signal distributions corresponding to $d_g=0$ and $d_b=\bar{d}$. 

(b) It is also not strictly Blackwell dominated by joint signal distributions with $d_g \in \left(0, \tilde{d}\right]$ and $d_b=\bar{d}$, otherwise it is strictly Blackwell dominated by the joint signal distributions corresponding to $d_g=0$ and $d_b=\bar{d}$, because the latter strictly Blackwell dominates the former.

(c) We will prove that the posterior distribution implied by $d_g\in\left(\tilde{d},\check{d}_g\right)$ and $d_b=\bar{d}$ is not a mean preserving spread of the posterior distribution implied by $\left(\check{d}_g, \bar{d}\right)$. 

In the posterior distribution implied by $\left(\check{d}_g, \bar{d}\right)$, the probability of the posterior probability of $\omega_g$ being $1$ (observing $s_g^A s_g^B$) equals $\frac{\gamma-\check{d}_g}{2}$, the probability of the posterior probability of $\omega_g$ being $\frac{\check{d}_g}{\check{d}_g+1-\gamma}$ (observing $s_g^A s_b^B$ or $s_b^A s_g^B$) equals $\check{d}_g+1-\gamma$, and the probability of the posterior probability of $\omega_g$ being $\frac{1-\gamma-\check{d}_g}{\gamma-\check{d}_g}$ (observing $s_b^A s_b^B$) equals $\frac{\gamma-\check{d}_g}{2}$.

In the posterior distribution implied by $d_g\in\left(\tilde{d},\check{d}_g\right)$ and $d_b=\bar{d}$, the probability of the posterior probability of $\omega_g$ being $1$ (observing $s_g^A s_g^B$) equals $\frac{\gamma-d_g}{2}$, the probability of the posterior probability of $\omega_g$ being $\frac{d_g}{d_g+1-\gamma}$ (observing $s_g^A s_b^B$ or $s_b^A s_g^B$) equals $d_g+1-\gamma$, and the probability of the posterior probability of $\omega_g$ being $\frac{1-\gamma-d_g}{\gamma-d_g}$ (observing $s_b^A s_b^B$) equals $\frac{\gamma-d_g}{2}$.

Since 
\[
\tilde{d}=\frac{2\left(1-\gamma\right)^2}{2\gamma-1}>\frac{\left(1-\gamma\right)^2}{\gamma}
\] we have
\[
\frac{1-\gamma-\check{d}_g}{\gamma-\check{d}_g}<\frac{\check{d}_g}{\check{d}_g+1-\gamma}
\]
and
\[
\frac{1-\gamma-d_g}{\gamma-d_g}<\frac{d_g}{d_g+1-\gamma}
\] because both $d_g$ and $\check{d}_g$ are larger than $\tilde{d}$. So the lowest posterior probability of $\omega_g$ in the posterior distribution implied by $\left(\check{d}_g, \bar{d}\right)$ is $\frac{1-\gamma-\check{d}_g}{\gamma-\check{d}_g}$, while the lowest posterior probability of $\omega_g$ in the posterior distribution implied by $d_g\in\left(\tilde{d},\check{d}_g\right)$ and $d_b=\bar{d}$ is $\frac{1-\gamma-d_g}{\gamma-d_g}$. Note
\[
\frac{1-\gamma-d_g}{\gamma-d_g}>\frac{1-\gamma-\check{d}_g}{\gamma-\check{d}_g}
\] As a result, the posterior distribution implied by $d_g\in\left(\tilde{d},\check{d}_g\right)$ and $d_b=\bar{d}$ is not a mean preserving spread of the posterior distribution implied by $\left(\check{d}_g, \bar{d}\right)$ because a mean preserving spread does not increase the lowest posterior probability of $\omega_g$.

(d) We will prove that the posterior distribution implied by $d_g \in\left(\check{d}_g,\bar{d}\right]$ and $d_b=\bar{d}$ is not a mean preserving spread of the posterior distribution implied by $\left(\check{d}_g, \bar{d}\right)$. (This case is trivial when $\check{d}_g=\bar{d}$)

In the posterior distribution implied by $\left(\check{d}_g, \bar{d}\right)$, the probability of the posterior probability of $\omega_g$ being $1$ (observing $s_g^A s_g^B$) equals $\frac{\gamma-\check{d}_g}{2}$.

In the posterior distribution implied by $d_g \in\left(\check{d}_g,\bar{d}\right]$ and $d_b=\bar{d}$, the probability of the posterior probability of $\omega_g$ being $1$ (observing $s_g^A s_g^B$) equals $\frac{\gamma-d_g}{2}$. Note
\[
\frac{\gamma-d_g}{2}<\frac{\gamma-\check{d}_g}{2}
\] As a result, the posterior distribution implied by $d_g \in\left(\check{d}_g,\bar{d}\right]$ and $d_b=\bar{d}$ is not a mean preserving spread of the posterior distribution implied by $\left(\check{d}_g, \bar{d}\right)$ because a mean preserving spread does not decrease the probability of the posterior probability of $\omega_g$ being 1.

(e) We will prove that the posterior distribution implied by $d_g=\bar{d}$ and $d_b\in\left(0, \bar{d}\right)$ is not a mean preserving spread of the posterior distribution implied by $\left(\check{d}_g, \bar{d}\right)$. 

In the posterior distribution implied by $\left(\check{d}_g, \bar{d}\right)$, the probability of the posterior probability of $\omega_g$ being $1$ (observing $s_g^A s_g^B$) equals $\frac{\gamma-\check{d}_g}{2}$.

In the posterior distribution implied by $d_g=\bar{d}$ and $d_b\in\left(0, \bar{d}\right)$, the probability of the posterior probability of $\omega_g$ being $1$ equals 0. Note
\[
0<\frac{\gamma-\check{d}_g}{2}
\] As a result, the posterior distribution implied by $d_g=\bar{d}$ and $d_b\in\left(0, \bar{d}\right)$ is not a mean preserving spread of the posterior distribution implied by $\left(\check{d}_g, \bar{d}\right)$ because a mean preserving spread does not decrease the probability of the posterior probability of $\omega_g$ being 1.

(f) We will prove that the posterior distribution implied by the joint signal distributions corresponding to $d_g=\bar{d}$ and $d_b=0$ is not a mean preserving spread of the posterior distribution implied by $\left(\check{d}_g, \bar{d}\right)$.

In the posterior distribution implied by $\left(\check{d}_g, \bar{d}\right)$, the probability of the posterior probability of $\omega_g$ being $1$ (observing $s_g^A s_g^B$) equals $\frac{\gamma-\check{d}_g}{2}$.

In the posterior distribution implied by the joint signal distributions corresponding to $d_g=\bar{d}$ and $d_b=0$, the probability of the posterior probability of $\omega_g$ being $1$ equals $1-\gamma$. Note
\[
1-\gamma< \frac{\gamma-\left(1-\gamma\right)}{2} \leq \frac{\gamma-\check{d}_g}{2}
\] when $\alpha \in \left(\frac{3}{4}, 1\right)$. As a result, the posterior distribution implied by the joint signal distributions corresponding to $d_g=\bar{d}$ and $d_b=0$ is not a mean preserving spread of the posterior distribution implied by $\left(\check{d}_g, \bar{d}\right)$ because a mean preserving spread does not decrease the probability of the posterior probability of $\omega_g$ being 1.

In summary, there are no distributions of posteriors implied by joint signal distributions in $\mathcal{S}$ that are mean preserving spreads of the distributions of posteriors implied by joint signal distributions with $d_g=\check{d}_g \in \left(\tilde{d},\bar{d}\right]$ and $d_b=\bar{d}$. So the joint signal distributions with $d_g=\check{d}_g \in \left(\tilde{d},\bar{d}\right]$ and $d_b=\bar{d}$ are not strictly Blackwell dominated by any joint signal in $\mathcal{S}$.

(5) The proof that the joint signal distributions with $d_g=\bar{d}$ and $d_b\in\left(\tilde{d},\bar{d}\right)$ are not strictly Blackwell dominated by any joint signal in $\mathcal{S}$ is similar to (4).

\subsection{Proof of Proposition \ref{high_info}}\
\label{HighInfoProof}\bigskip

The condition in the proposition implies that  $\bar d_g=1-\beta_g$ and $\bar d_b=1-\beta_b$. Therefore, the joint distribution which maximizes the probability of disagreement in both states is the distribution in Table \ref{MaximalDisagreement}. Table \ref{MaximalDisagreement} shows that under the conditions of the proposition agreement reveals the state, and that the good state is revealed with probability $(\alpha_g+\beta_g-1)/2$ and the bad state is revealed with probability $(\alpha_b+\beta_b-1)/2$. If $(\alpha_g,\alpha_b,\beta_g,\beta_b)\in (2/3, 1)^4$, then a lower bound for both probabilities is $1/6$.\medskip

\begin{table}[h]
    \begin{center}
    \setcellgapes{3pt}
    \makegapedcells
\begin{tabular}{c | *{2}{>{$}w{c}{6em}<{$} |}}
\mcc{}  & \mcc{$s^B_g$}     & \mcc{$s^B_b$}     \\
    \cline{2-3}
$s^A_g$       & \alpha_g+\beta_g-1  & 1-\beta_g \\
    \cline{2-3}
$s^A_b$       & 1-\alpha_g   & 0 \\
    \cline{2-3}
\mcc{}  & \mcc[2]{$\omega_g$}
\end{tabular}
    \hskip 15mm
\begin{tabular}{c | *{2}{>{$}w{c}{6em}<{$} |}}
\mcc{}  & \mcc{$s^B_g$}     & \mcc{$s^B_b$}     \\
    \cline{2-3}
$s^A_g$       & 0 & 1-\alpha_b  \\
    \cline{2-3}
$s^A_b$       &  1-\beta_b   & \alpha_b+\beta_b-1   \\
    \cline{2-3}
\mcc{}  & \mcc[2]{$\omega_b$}
\end{tabular}
    \end{center}
\captionof{table}{The joint distribution corresponding to $d_g=\bar d_g$ and $d_b=\bar d_b$ when $\alpha_g+\beta_g>1$ and $\alpha_b+\beta_b>1$.}
\label{MaximalDisagreement}
\end{table}

By Corollary \ref{EverythingDominated}, if there is a distribution with interior parameters $(d_g,d_b)$ that strictly Blackwell dominates the distribution with parameters $(\bar d_g,\bar d_b)$ then it is also strictly dominated by a distribution with boundary parameters $(d_g,d_b)$. We prove that no distribution on the boundary that is different from $(\bar d_g, \bar d_b)$ strictly dominates $(\bar d_g, \bar d_b)$.\medskip

Because any strictly Blackwell dominating distribution must imply a posterior distribution that is a mean preserving spread of the posterior distribution implied by $(\bar d_g, \bar d_b)$, any strictly Blackwell dominating distribution must imply probabilities of at least $1/6$ for the posteriors 0 and 1 each.\medskip

If one of the two disagreement parameters is neither equal to its maximal nor to its minimal value, then all  joint signal realizations have strictly positive probability in the corresponding state. But then only this state can receive posterior probability 1 with positive probability. It is impossible for the other state. Therefore, for posteriors 0 and 1 to be attached strictly positive probability, it is necessary that both disagreement probabilities equal either their maximum or their minimum values.\medskip

It remains to consider the joint distributions corresponding to $(\underline d_g, \underline d_b)$, $(\bar d_g, \underline d_b)$, and $(\underline d_g, \bar d_b)$. The joint distribution corresponding to $(\underline d_g, \underline d_b)$ is shown in Table \ref{MinimalDisagreement} which is the general version of Tables \ref{joint3} and \ref{joint4}. Table \ref{MinimalDisagreement} shows that agreement will not imply a posterior of 0 or 1 in this case. Therefore, for posterior 0 and posterior 1 to have positive probabilities, one of the two types of disagreement must only occur in state $\omega_g$ and reveal  $\omega_g$ and the other type of disagreement must only occur in state $\omega_b$ and reveal $\omega_b$. This is the case if and only if either $\alpha_g>\beta_g$ and $\alpha_b>\beta_b$ or $\alpha_g<\beta_g$ and $\alpha_b<\beta_b$.  In the first case, the probabilities of the two types of disagreement are $(\alpha_g-\beta_g)/2$ and $(\alpha_b-\beta_b)/2$, which, under the assumption of the proposition, are both strictly less than $1/6$. The second case is similar. Thus, the posteriors 0 and 1 can only occur with a probability that is smaller than their value if disagreement probabilities are maximal, and the joint distribution with minimal disagreement probabilities does not strictly Blackwell dominate the joint probability distribution with maximum disagreement probabilities.\medskip

\begin{table}[h]
    \begin{center}
    \setcellgapes{3pt}
    \makegapedcells
\begin{tabular}{c | *{2}{>{$}w{c}{10em}<{$} |}}
\mcc{}  & \mcc{$s^B_g$}     & \mcc{$s^B_b$}     \\
    \cline{2-3}
$s^A_g$       & \min\{\alpha_g, 
 \beta_g\}  & \max\{0,\alpha_g-\beta_g\} \\
    \cline{2-3}
$s^A_b$       & \max\{\beta_g-\alpha_g, 0\}  & \min\{1-\beta_g, 1-\alpha_g\}  \\
    \cline{2-3}
\mcc{}  & \mcc[2]{$\omega_g$}
\end{tabular}
    \hskip 15mm
\begin{tabular}{c | *{2}{>{$}w{c}{10em}<{$} |}}
\mcc{}  & \mcc{$s^B_g$}     & \mcc{$s^B_b$}     \\
    \cline{2-3}
$s^A_g$       & \min\{1-\beta_b,1-\alpha_b\} & \max\{\beta_b-\alpha_b,0\}  \\
    \cline{2-3}
$s^A_b$       &  \max\{0,\alpha_b-\beta_b\}   & \min\{\alpha_b,\beta_b\}   \\
    \cline{2-3}
\mcc{}  & \mcc[2]{$\omega_b$}
\end{tabular}
    \end{center}
    \captionof{table}{The joint distribution corresponding to $d_g=\underline d_g$ and $d_b=\underline d_b$.}
    \label{MinimalDisagreement}
\end{table}

Finally consider the joint distributions corresponding to  $(\bar d_g, \underline d_b)$. The case of the joint distribution corresponding to $(\underline d_g, \bar d_b)$ is analogous. When the probability of disagreement is maximal in state $\omega_g$ but minimal in state $\omega_b$, then the joint distribution of signals in state $\omega_g$ is the one shown in Table \ref{MaximalDisagreement} on the left, and the joint distribution of the two signals in state $\omega_b$ is the one shown in the bottom part of Table \ref{MinimalDisagreement}. These tables show that the good state is revealed only by disagreement, and the probability of revealing disagreement is at $(1-\alpha_g)/2$ or $(1-\beta_g)/2$. But if $\alpha_g$ and $\beta_g$ are contained in $(2/3,1)$ this expression is strictly less than $1/6$.  Therefore, the state $\omega_g$ is revealed less frequently than it is when both disagreement probabilities are maximized, and the joint distribution with maximal disagreement probabilities is not strictly Blackwell dominated by the distribution with parameters $(\bar d_g, \underline d_b)$.\bigskip

\subsection{Proof of Proposition \ref{twocorners}}\
\label{TwoCornersProof}\

\bigskip

(i) We prove that, if the joint signal distribution corresponding to $d_g=\bar d_g$ and $d_b=\underline d_b$ is strictly Blackwell dominated, then it is strictly Blackwell dominated by the joint signal distribution corresponding to $d_g=\underline d_g$ and $d_b=\bar d_b$. The converse to this statement also holds but we omit the proof because it is symmetric to the proof that we present. The proposition then follows because the two joint distributions cannot strictly Blackwell dominate each other, and hence at least one of them is strictly Blackwell undominated.\medskip

By Corollary \ref{EverythingDominated}, if there is a distribution with interior parameters $(d_g,d_b)$ that strictly Blackwell dominates the distribution with parameters $(\bar d_g,\underline d_b)$ then it is also strictly dominated by a distribution with boundary parameters $(d_g,d_b)$. We prove that no distribution on the boundary that is different from  $(\underline d_g, \bar d_b)$ strictly dominates $(\bar d_g, \underline d_b)$.\medskip

\begin{table}[h]
    \begin{center}
    \setcellgapes{3pt}
    \makegapedcells
\begin{tabular}{c | *{2}{>{$}w{c}{10em}<{$} |}}
\mcc{}  & \mcc{$s^B_g$}     & \mcc{$s^B_b$}     \\
    \cline{2-3}
$s^A_g$       & \max\{0, \alpha_g+\beta_g-1\}  & \min\{\alpha_g, 1-\beta_g\} \\
    \cline{2-3}
$s^A_b$       & \min\{\beta_g, 1-\alpha_g\}  & \max\{1-\alpha_g-\beta_g, 0\}  \\
    \cline{2-3}
\mcc{}  & \mcc[2]{$\omega_g$}
\end{tabular}
    \hskip 15mm
\begin{tabular}{c | *{2}{>{$}w{c}{10em}<{$} |}}
\mcc{}  & \mcc{$s^B_g$}     & \mcc{$s^B_b$}     \\
    \cline{2-3}
$s^A_g$       & \min\{1-\beta_b,1-\alpha_b\} & \max\{\beta_b-\alpha_b,0\}  \\
    \cline{2-3}
$s^A_b$       &  \max\{0,\alpha_b-\beta_b\}   & \min\{\alpha_b,\beta_b\}   \\
    \cline{2-3}
\mcc{}  & \mcc[2]{$\omega_b$}
\end{tabular}
    \end{center}
    \captionof{table}{The joint distribution corresponding to $d_g=\bar d_g$ and $d_b=\underline d_b$.}
    \label{lowerright}
\end{table}

Table~\ref{lowerright} indicates that the joint distribution with $(\bar d_g,\underline d_b)$ leads with positive probability to posteriors 0 and 1 because at least one type of agreement occurs with probability 0 in state $\omega_g$, and at least one type of disagreement occurs with probability 0 in state $\omega_b$.  Because any strictly Blackwell dominating distribution must result from  a mean preserving spread of the posterior distribution, also any strictly Blackwell dominating distribution must imply a positive probability that the posterior is 0 and a positive probability that the posterior is 1.\medskip

If one of the two disagreement parameters is neither equal to its maximal nor to its minimal value, then all  joint signal realizations have strictly positive probability in the corresponding state. But then this state only can receive posterior probability 1 with positive probability. It is impossible for the other state. Therefore, for posteriors 0 and 1 to have strictly positive probability, it is necessary that both disagreement probabilities equal either their maximum or their minimum.\medskip

It remains to consider the joint distributions corresponding to $(\underline d_g, \underline d_b)$ and $(\bar d_g, \bar d_b)$. The joint distribution corresponding to  $(\underline d_g, \underline d_b)$ was shown in Table \ref{MinimalDisagreement}. It is easily seen in this table that agreement cannot reveal the state because agreement occurs with positive probability in both states. Therefore, for posteriors 0 and 1 to have positive probabilities, one of the two types of disagreement must only occur in state $\omega_g$ and reveal  $\omega_g$ and the other type of disagreement must only occur in state $\omega_b$ and reveal $\omega_b$. The disagreement that reveals $\omega_g$ occurs with probability zero in state $\omega_b$, and therefore it also occurs with probability zero in state $\omega_b$ under the signal distribution  $(\bar d_g, \underline d_b)$, but under this signal distribution the disagreement occurs more frequently in state $\omega_g$, because in that state disagreement probabilities are maximal rather than minimal. Therefore, the posterior belief 1 is induced with higher probability by  $(\bar d_g, \underline d_b)$, and therefore $(\underline d_g, \underline d_b)$ does not strictly Blackwell dominate $(\bar d_g, \underline d_b)$.\medskip

Finally, consider the joint distribution corresponding to $(\bar d_g, \bar d_b)$. In this case disagreement cannot reveal the state, because both types of disagreement occur with positive probability in both states, as can be seen from Table \ref{joint1} and inequality (\ref{range}). Therefore, for posteriors 0 and 1 to have positive probabilities,  it must be that one of the two types of agreement only occurs in state $\omega_g$ and reveals $\omega_g$ and the other type of agreement only occurs in state $\omega_b$ and reveals $\omega_b$. The type of agreement that reveals $\omega_b$ occurs with probability 0 in state $\omega_g$, but with positive probability in state $\omega_b$. It will also occur with zero probability in state $\omega_g$ under the distribution  $(\bar d_g,\underline d_b)$. But it will occur with higher probability under the distribution $(\bar d_g,\underline d_b)$ in state $\omega_b$ than under the distribution  $(\bar d_g, \bar d_b)$ because the former distribution maximizes the probability of agreement in state $\omega_b$. Therefore, the posterior belief 0 is induced with higher probability by  $(\bar d_g, \underline d_b)$, and therefore $(\bar d_g, \bar d_b)$ does not strictly Blackwell dominate $(\bar d_g, \underline d_b)$.\bigskip

(ii) Note that under the assumptions of the proposition:
\[ \alpha_g+\beta_g>1 \mbox{ and }  \alpha_b+\beta_b>1.\]
Recall also that the proposition assumes:
\[
\left(\alpha_g-\beta_g\right)\left(\alpha_b-\beta_b\right)\neq 0.
\] 
We now consider two cases: (ii.a) $\alpha_g>\beta_g$ and $\alpha_b<\beta_b$; (ii.b) $\alpha_g>\beta_g$ and $\alpha_b>\beta_b$. Other cases are symmetric.\medskip 

First consider case (ii.a). We display the two joint signal distributions referred to in the proposition in Tables \ref{MinMax} and \ref{MaxMin}. 

\begin{table}[h]
    \begin{center}
    \setcellgapes{3pt}
    \makegapedcells
\begin{tabular}{c | *{2}{>{$}w{c}{6 em}<{$} |}}
\mcc{}  & \mcc{$s^B_g$}     & \mcc{$s^B_b$}     \\
    \cline{2-3}
$s^A_g$       & \beta_g  & \alpha_g-\beta_g \\
    \cline{2-3}
$s^A_b$       & 0   & 1-\alpha_g  \\
    \cline{2-3}
\mcc{}  & \mcc[2]{$\omega_g$}
\end{tabular}
    \hskip 15mm
\begin{tabular}{c | *{2}{>{$}w{c}{6em}<{$} |}}
\mcc{}  & \mcc{$s^B_g$}     & \mcc{$s^B_b$}     \\
    \cline{2-3}
$s^A_g$       & 0 &1-\alpha_b  \\
    \cline{2-3}
$s^A_b$       &  1-\beta_b  & \alpha_b+\beta_b-1   \\
    \cline{2-3}
\mcc{}  & \mcc[2]{$\omega_b$}
\end{tabular}
    \end{center}
\captionof{table}{The joint distribution corresponding to $d_g=\underline d_g$ and $d_b=\bar d_b$ when $\alpha_g+\beta_g>1$, $\alpha_b+\beta_b>1$,  $\alpha_g>\beta_g$, and $\beta_b>\alpha_b$.}
\label{MinMax}
\end{table}

\begin{table}[H]
    \begin{center}
    \setcellgapes{3pt}
    \makegapedcells
\begin{tabular}{c | *{2}{>{$}w{c}{6 em}<{$} |}}
\mcc{}  & \mcc{$s^B_g$}     & \mcc{$s^B_b$}     \\
    \cline{2-3}
$s^A_g$       & \alpha_g+\beta_g-1 & 1-\beta_g \\
    \cline{2-3}
$s^A_b$       & 1-\alpha_g   & 0  \\
    \cline{2-3}
\mcc{}  & \mcc[2]{$\omega_g$}
\end{tabular}
    \hskip 15mm
\begin{tabular}{c | *{2}{>{$}w{c}{6em}<{$} |}}
\mcc{}  & \mcc{$s^B_g$}     & \mcc{$s^B_b$}     \\
    \cline{2-3}
$s^A_g$       &1- \beta_b &\beta_b-\alpha_b\\
    \cline{2-3}
$s^A_b$       &  0 & \alpha_b   \\
    \cline{2-3}
\mcc{}  & \mcc[2]{$\omega_b$}
\end{tabular}
    \end{center}
\captionof{table}{The joint distribution corresponding to $d_g=\bar d_g$ and $d_b=\underline d_b$ when $\alpha_g+\beta_g>1$, $\alpha_b+\beta_b>1$,  $\alpha_g>\beta_g$, and $\beta_b>\alpha_b$.}
\label{MaxMin}
\end{table}

In Table \ref{MinMax} the posterior probability of  $\omega_g$ equals 1 with probability $\beta_g/2$ whereas in Table \ref{MaxMin} it equals 1 with the lower probability $(1-\alpha_g)/2$. On the other hand, in Table \ref{MinMax} the posterior probability of $\omega_g$ equals 0 with probability $(1-\beta_b)/2$ whereas in Table \ref{MaxMin} it equals 0 with the higher probability  $\alpha_b/2$. It follows that neither distribution can be a mean-preserving spread of the other, and therefore neither of the two joint distributions strictly Blackwell dominates the other. By the result in part (i) of the proposition, the claim follows.\medskip 

Next consider case (ii.b). The joint distribution corresponding to $d_g=\underline d_g$ and $d_b=\bar d_b$ is the same as case (ii.a). The joint distribution corresponding to $d_g=\bar d_g$ and $d_b=\underline d_b$ is shown in Table \ref{MaxMin2}. 
\begin{table}[H]
    \begin{center}
    \setcellgapes{3pt}
    \makegapedcells
\begin{tabular}{c | *{2}{>{$}w{c}{6 em}<{$} |}}
\mcc{}  & \mcc{$s^B_g$}     & \mcc{$s^B_b$}     \\
    \cline{2-3}
$s^A_g$       & \alpha_g+\beta_g-1 & 1-\beta_g \\
    \cline{2-3}
$s^A_b$       & 1-\alpha_g   & 0  \\
    \cline{2-3}
\mcc{}  & \mcc[2]{$\omega_g$}
\end{tabular}
    \hskip 15mm
\begin{tabular}{c | *{2}{>{$}w{c}{6em}<{$} |}}
\mcc{}  & \mcc{$s^B_g$}     & \mcc{$s^B_b$}     \\
    \cline{2-3}
$s^A_g$       &1- \alpha_b &0\\
    \cline{2-3}
$s^A_b$       &  \alpha_b-\beta_b & \beta_b   \\
    \cline{2-3}
\mcc{}  & \mcc[2]{$\omega_b$}
\end{tabular}
    \end{center}
\captionof{table}{The joint distribution corresponding to $d_g=\bar d_g$ and $d_b=\underline d_b$ when $\alpha_g+\beta_g>1$, $\alpha_b+\beta_b>1$,  $\alpha_g>\beta_g$, and $\alpha_b>\beta_b$.}
\label{MaxMin2}
\end{table}
In Table \ref{MinMax} the posterior probability of $\omega_g$ equals 1 with probability $\beta_g/2$ whereas in Table \ref{MaxMin2} it equals 1 with the lower probability $(1-\beta_g)/2$. On the other hand, in Table \ref{MinMax} the posterior probability of $\omega_g$ equals 0 with probability $(1-\beta_b)/2$ whereas in Table \ref{MaxMin2} it equals 0 with the higher probability  $\beta_b/2$. It follows that neither distribution can be a mean-preserving spread of the other, and therefore neither of the two joint distributions strictly Blackwell dominates the other. By the result in part (i) of the Proposition, the claim follows.\bigskip

\section{Proofs for Section \ref{extensions}}\bigskip

\subsection{Proof of Proposition~\ref{fullrank_unique}}

\label{fullrank_unique_proof}


$s^A$ Blackwell dominates $s^B$ implies there exists a Markov matrix $G$ such that $P^B=P^A G$. The garbling joint distribution is pinned down by $G$. So the proposition is equivalent to ``If $P^A$ has full column rank, then $G$ is unique.''

\begin{lemma}
If $P^A$ has full column rank, then $\left(P^A\right)^T P^A$ is invertible.
\end{lemma}
\begin{proof}
Note that
\begin{align*}
&\left(P^A\right)^T P^Ax=0\\
\Rightarrow & x^T \left(P^A\right)^T P^Ax=0\\
\Rightarrow & \lVert P^A x \rVert^2=0 \\
\Rightarrow & P^A x=0 \\
\Rightarrow & x=0.
\end{align*} The last implication sign holds because $P^A$ has full column rank. $\left(P^A\right)^T P^Ax=0 \Rightarrow x=0$ indicates $\left(P^A\right)^T P^A$ has full column rank. Note that $\left(P^A\right)^T P^A$ is a square matrix. So it has full rank and is thus invertible.
\end{proof} 
Then 
\begin{align*}
&P^B=P^A G\\
\Rightarrow &\left(P^A\right)^T P^B=\left(P^A\right)^T P^A G\\
\Rightarrow & \left(\left(P^A\right)^T P^A\right)^{-1}\left(P^A\right)^T P^B=G.
\end{align*}

\subsection{Proof of Proposition \ref{extreme_posterior}}\
\label{extreme_posterior_Proof}\
\bigskip


Denote the Blackwell worst joint distribution by $s^*$ and its Markov matrix by $P^*$. Since there are only two states, the convex hulls of the two sets of posterior beliefs coincide if and only if both the highest and the lowest posteriors coincide. Below we show that the highest posterior is the same; the lowest posterior follows by a symmetric argument. Thus we show that 
\begin{align*}
&\max\left\{\max_{s \in S^A}\frac{P^A\left(\omega_g\right)\left(s\right)}{P^A\left(\omega_g\right)\left(s\right)+P^A\left(\omega_b\right)\left(s\right)}, \max_{s \in S^B}\frac{P^B\left(\omega_g\right)\left(s\right)}{P^B\left(\omega_g\right)\left(s\right)+P^B\left(\omega_b\right)\left(s\right)}\right\}\\
=&\max_{s \in supp\left(s^*\right)}\frac{P^*\left(\omega_g\right)\left(s\right)}{P^*\left(\omega_g\right)\left(s\right)+P^*\left(\omega_b\right)\left(s\right)}
\end{align*} where ``supp'' denotes the support.

Denote the first row of $P^A$ by $P_{1\cdot}^A$ and the second row of $P^A$ by $P_{2\cdot}^A$. The notation for $P^B$ and $P^*$ is similar. Denote by $e_1, \cdots, e_{\vert S^A \vert}$ the standard basis and $\vec{0}$ the zero vector in $\mathds{R}^{\vert S^A \vert}$. Note that
\begin{align*}
&\max_{s \in S^A}\frac{P^A\left(\omega_g\right)\left(s\right)}{P^A\left(\omega_g\right)\left(s\right)+P^A\left(\omega_b\right)\left(s\right)}\\
=&\max_{\sigma \in e_1, \cdots, e_{\vert S^A \vert}}\frac{P_{1\cdot}^A \sigma}{P_{1\cdot}^A \sigma+P_{2\cdot}^A \sigma}\\
=&\max_{\sigma \in \left[0,1\right]^{\vert S^A \vert}\setminus\left\{\vec{0}\right\}}\frac{P_{1\cdot}^A \sigma}{P_{1\cdot}^A \sigma+P_{2\cdot}^A \sigma}\\
=&\max_{\left(\rho_1, \rho_2\right) \in Z^A\setminus\left\{\left(0,0\right)\right\}}\frac{\rho_1}{\rho_1+\rho_2}.\\
\end{align*} The first equality follows from algebra. The second holds because every element of $\left[0,1\right]^{\vert S^A \vert}\setminus\left\{\vec{0}\right\}$ is a conic combination of $e_1, \cdots, e_{\vert S^A \vert}$ with at least one coefficient being positive. The third follows the definition of $Z^A$. Similarly,

\[
\max_{s \in S^B}\frac{P^B\left(\omega_g\right)\left(s\right)}{P^B\left(\omega_g\right)\left(s\right)+P^B\left(\omega_b\right)\left(s\right)}=\max_{\left(\rho_1, \rho_2\right) \in Z^B\setminus\left\{\left(0,0\right)\right\}}\frac{\rho_1}{\rho_1+\rho_2}.
\]

\[
\max_{s \in supp\left(s^*\right)}\frac{P^*\left(\omega_g\right)\left(s\right)}{P^*\left(\omega_g\right)\left(s\right)+P^*\left(\omega_b\right)\left(s\right)}=\max_{\left(\rho_1, \rho_2\right) \in Z^*\setminus\left\{\left(0,0\right)\right\}}\frac{\rho_1}{\rho_1+\rho_2}.
\]

Lemmas 2 and 3 in \cite{DIL2023} imply $Z^*=co(Z^A\cup Z^B)$ and thus
\[
\max\left\{\max_{\left(\rho_1, \rho_2\right) \in Z^A\setminus\left\{\left(0,0\right)\right\}}\frac{\rho_1}{\rho_1+\rho_2}, \max_{\left(\rho_1, \rho_2\right) \in Z^B\setminus\left\{\left(0,0\right)\right\}}\frac{\rho_1}{\rho_1+\rho_2}\right\}=\max_{\left(\rho_1, \rho_2\right) \in Z^*\setminus\left\{\left(0,0\right)\right\}}\frac{\rho_1}{\rho_1+\rho_2}.
\]

\subsection{Economic interpretation of $P^A$ having full column rank}
\label{appendix_rank}

\begin{proposition}
If $P$ has full column rank, then for any full support prior, the posteriors of the realizations are pairwise distinct.
\label{distinct}
\end{proposition}
\begin{proof}
Denote a generic state by $\omega_i$ and a generic signal realization by $s_j$. The probability of observing realization $s_j$ conditional on $\omega_i$ is $P_{ij}$. We prove the contrapositive. Suppose there exists a full support $\mu$ such that realizations $j$ and $j'$ lead to the same posterior belief. Denote the prior probability of $\omega_i$ by $\mu_i$. $\mu$ has full support implies $\sum_{k=1}^{\lvert \Omega \rvert}\mu_k P_{kj}$ and $\sum_{k=1}^{\lvert \Omega \rvert}\mu_k P_{kj'}$ are both positive. Then we have
\[
\frac{\mu_i P_{ij}}{\sum_{k=1}^{\lvert \Omega \rvert}\mu_k P_{kj}}=\frac{\mu_i P_{ij'}}{\sum_{k=1}^{\lvert \Omega \rvert}\mu_k P_{kj'}}
\] for all $i=1, \cdots, \lvert \Omega \rvert$. $\mu_i>0$ implies 
\[
P_{ij}=\frac{\sum_{k=1}^{\lvert \Omega \rvert}\mu_k P_{kj}}{\sum_{k=1}^{\lvert \Omega \rvert}\mu_k P_{kj'}}P_{ij'}
\] for all $i=1, \cdots, \lvert \Omega \rvert$. Then column $j$ is a scalar multiple of column $j'$ and thus $P$ does not have full column rank.
\end{proof}

If the signal has two realizations, then the converse of Proposition~\ref{distinct} holds.

\begin{proposition}
Suppose the signal has two realizations. If for any full support prior, the posteriors of the realizations are pairwise distinct, then $P$ has full column rank.
\label{two_full}
\end{proposition}

\begin{proof}
We prove the contrapositive. Denote the first and second column by $P_{\cdot 1}$ and $P_{\cdot 2}$. $P$ not having full column rank implies there exists $t, w \in \mathds{R}$, not all zero, such that $tP_{\cdot 1}+wP_{\cdot 2}=0$. Note that neither $P_{\cdot 1}$ nor $P_{\cdot 2}$ is a zero vector, so both $t$ and $w$ are nonzero. As a result, $P_{\cdot 1}=-\frac{w}{t}P_{\cdot 2}$. Note that all elements of $P_{\cdot 1}$ and $P_{\cdot 2}$ are nonnegative, so $-\frac{w}{t}>0$. For any full support prior $\mu$, we have
\[
\frac{\mu_i P_{i1}}{\sum_{k=1}^{\lvert \Omega \rvert}\mu_k P_{k1}}=\frac{-\frac{w}{t}\mu_i P_{i2}}{-\frac{w}{t}\sum_{k=1}^{\lvert \Omega \rvert}\mu_k P_{k2}}=\frac{\mu_i P_{i2}}{\sum_{k=1}^{\lvert \Omega \rvert}\mu_k P_{k2}}
\] for all $i=1, \cdots, \lvert \Omega \rvert$. So the posteriors of $s_1$ and $s_2$ are identical.
\end{proof}

Note that the converse of Proposition~\ref{distinct} does not hold if the signal has more than two realizations. Consider the following Markov matrix:
\[
\begin{pmatrix}
0.5 & 0 & 0.5\\
0 & 0.5 & 0.5
\end{pmatrix}.
\] For any full support prior, the posterior after observing $s_1$ is $\omega_1$ for sure, that for $s_2$ is $\omega_2$ for sure, and that for $s_3$ is the prior. It is easy to see all these posteriors are distinct. However, this Markov matrix does not have full column rank because the third column is the sum of the first and second columns.

The reason is that ``for any full support prior, the posteriors of the realizations are distinct'' implies no column is a scalar multiple of another column. When the signal has two realizations, it is equivalent to full column rank, but not necessarily the case when the signal has more than two realizations.

\subsection{Corollary \ref{EverythingDominated} is still true when one or both marginal distributions are uninformative}
\label{uninformative}

\begin{proof}
If $\alpha_g+\alpha_b>1$ and $\beta_g+\beta_b=1$, then signal $A$ strictly Blackwell dominates signal $B$. Then the proof of the first sentence of Proposition~\ref{worst_dom} goes through and thus Corollary~\ref{EverythingDominated} holds.

Now consider the case where $\alpha_g+\alpha_b=1$ and $\beta_g+\beta_b=1$.

\begin{table}[H]
    \begin{center}
    \setcellgapes{3pt}
    \makegapedcells
\begin{tabular}{c | *{2}{>{$}w{c}{6em}<{$} |}}
\mcc{}  & \mcc{$s^B_g$}     & \mcc{$s^B_b$}     \\
    \cline{2-3}
$s^A_g$       & \alpha_g-d_g  & d_g \\
    \cline{2-3}
$s^A_b$       & (\beta_g-\alpha_g)+d_g   & (1-\beta_g)-d_g  \\
    \cline{2-3}
\mcc{}  & \mcc[2]{$\omega_g$}
\end{tabular}
    \hskip 15mm
\begin{tabular}{c | *{2}{>{$}w{c}{6em}<{$} |}}
\mcc{}  & \mcc{$s^B_g$}     & \mcc{$s^B_b$}     \\
    \cline{2-3}
$s^A_g$       & \beta_g-d_b & (\alpha_g-\beta_g)+d_b  \\
    \cline{2-3}
$s^A_b$       &  d_b   & (1-\alpha_g)-d_b   \\
    \cline{2-3}
\mcc{}  & \mcc[2]{$\omega_b$}
\end{tabular}
    \end{center}
\captionof{table}{A generic joint signal distribution with $\alpha_g+\alpha_b=1$ and $\beta_g+\beta_b=1$.}
\end{table} To ensure that all probabilities in the table are non-negative, the two parameters have to satisfy: 

\begin{equation*}
\begin{split}
  \max\{0, \alpha_g-\beta_g\} & \leq d_g \leq \min\{\alpha_g, 1-\beta_g\} , \text{ and} \\
  \max\{0, \beta_g-\alpha_g\} & \leq d_b \leq \min\{1-\alpha_g, \beta_g\} \,.
\end{split}
\end{equation*}

The joint distribution corresponding to $\left(\underline d_g, \underline d_b\right)$ is as follows.

\begin{table}[H]
    \begin{center}
    \setcellgapes{3pt}
    \makegapedcells
\begin{tabular}{c | *{2}{>{$}w{c}{8em}<{$} |}}
\mcc{}  & \mcc{$s^B_g$}     & \mcc{$s^B_b$}     \\
    \cline{2-3}
$s^A_g$       & \min\left\{\alpha_g, \beta_g\right\}  & \max\left\{0,\alpha_g-\beta_g\right\} \\
    \cline{2-3}
$s^A_b$       & \max\left\{\beta_g-\alpha_g, 0\right\}   & \min\left\{1-\alpha_g, 1-\beta_g\right\}  \\
    \cline{2-3}
\mcc{}  & \mcc[2]{$\omega_g$}
\end{tabular}
    \hskip 15mm
\begin{tabular}{c | *{2}{>{$}w{c}{8em}<{$} |}}
\mcc{}  & \mcc{$s^B_g$}     & \mcc{$s^B_b$}     \\
    \cline{2-3}
$s^A_g$       & \min\left\{\alpha_g, \beta_g\right\} & \max\left\{0,\alpha_g-\beta_g\right\}  \\
    \cline{2-3}
$s^A_b$       &  \max\left\{\beta_g-\alpha_g, 0\right\}   & \min\left\{1-\alpha_g, 1-\beta_g\right\}   \\
    \cline{2-3}
\mcc{}  & \mcc[2]{$\omega_b$}
\end{tabular}
    \end{center}
\end{table} It is easy to see that it is uninformative.

The joint distribution corresponding to $\left(\underline d_g, \bar d_b\right)$ is as follows.

\begin{table}[H]
    \begin{center}
    \setcellgapes{3pt}
    \makegapedcells
\begin{tabular}{c | *{2}{>{$}w{c}{8em}<{$} |}}
\mcc{}  & \mcc{$s^B_g$}     & \mcc{$s^B_b$}     \\
    \cline{2-3}
$s^A_g$       & \min\left\{\alpha_g, \beta_g\right\}  & \max\left\{0,\alpha_g-\beta_g\right\} \\
    \cline{2-3}
$s^A_b$       & \max\left\{\beta_g-\alpha_g, 0\right\}   & \min\left\{1-\alpha_g, 1-\beta_g\right\}  \\
    \cline{2-3}
\mcc{}  & \mcc[2]{$\omega_g$}
\end{tabular}
    \hskip 15mm
\begin{tabular}{c | *{2}{>{$}w{c}{8em}<{$} |}}
\mcc{}  & \mcc{$s^B_g$}     & \mcc{$s^B_b$}     \\
    \cline{2-3}
$s^A_g$       & \max\left\{\alpha_g+\beta_g-1, 0\right\} & \min\left\{1-\beta_g,\alpha_g\right\}  \\
    \cline{2-3}
$s^A_b$       &  \min\left\{1-\alpha_g, \beta_g\right\}   & \max\left\{0, 1-\alpha_g-\beta_g\right\}   \\
    \cline{2-3}
\mcc{}  & \mcc[2]{$\omega_b$}
\end{tabular}
    \end{center}
\end{table}

Note at least one of $\max\left\{0,\alpha_g-\beta_g\right\}$ and $\max\left\{\beta_g-\alpha_g, 0\right\}$ is zero. The condition in Corollary 3 indicates $\alpha_g$, $1-\alpha_g$, $\beta_g$, and $1-\beta_g$ are all positive, in other words, $\alpha_g$ and $\beta_g$ are both in $\left(0,1\right)$. So both $\min\left\{1-\beta_g,\alpha_g\right\}$ and $\min\left\{1-\alpha_g, \beta_g\right\}$ are positive. As a result, at least one of $s^A_g s^B_b$ and $s^A_b s^B_g$ is revealing and thus the joint distribution corresponding to $\left(\underline d_g, \bar d_b\right)$ is informative.

If an interior joint distribution is uninformative, then it is strictly Blackwell dominated by $\left(\underline d_g, \bar d_b\right)$. If an interior joint distribution is informative, then it strictly Blackwell dominates $\left(\underline d_g, \underline d_b\right)$, then Lemma 3 implies it is strictly Blackwell dominated.

\end{proof}

\end{appendix}
\end{document}